\documentclass[reprint,nofootinbib,amsmath,amssymb,aps,pra,twocolumn]{revtex4-2}

\usepackage{dcolumn}% Align table columns on decimal point
\usepackage{xfrac}
\usepackage{dsfont,amsmath,amssymb,amsthm,bbm,graphicx,mathtools,bm,physics,enumerate}
\usepackage{thmtools,thm-restate}
\usepackage{xcolor}
\usepackage{array}

\usepackage[colorlinks=true,linkcolor=blue,citecolor=blue,urlcolor=blue]{hyperref}

\newcommand{\figref}[1]{Fig.~\ref{#1}}

\newcommand{\lemref}[1]{Lemma~\ref{#1}}
\newcommand{\thmref}[1]{Theorem~\ref{#1}}
\newcommand{\propref}[1]{Proposition~\ref{#1}}

\newtheorem{proposition}{Proposition}

\newtheorem{lemma}{Lemma}

\theoremstyle{definition}

\def\id{ {\mathbbm 1} }

\def\A{ {\mathcal A} }
\def\C{ {\mathcal C} }
\def\D{ {\mathcal D} }
\def\K{ {\mathcal K} }
\def\E{ {\mathcal E} }

\def\H{ {\mathcal H} }

\def\U{ {\mathcal U} }

\def\F{ {\mathcal F} }
\def\A{ {\mathcal A} }
\def\B{ {\mathcal B} }

\def\T{ {\mathcal T} }

\def\L{ {\mathcal L} }

\usepackage{graphicx} % Include figure files
\newcommand{\granada}{Quantum Thermodynamics and Computation Group, Department of Electromagnetism and Matter Physics,
University of Granada, Granada, Spain}

\begin{document}

\title{
 Gibbs-preserving covariant maps requiring large amounts of free energy
}

%Authors and affiliations
%-----------------

\author{Rhea Alexander}
\email{r.alexander@ugr.es}
%\author{Second Author}%

\affiliation{\granada}

\date{\today}

\begin{abstract}

The difficulty of characterizing thermal operations motivates the study of simpler resource theories of thermodynamics based on the framework of Gibbs-preserving maps. However, recent work [\textit{Phys.~Rev.~Lett.} \textbf{134}, 170201 (2025), arXiv:2507.23760 (2025)] has shown that there exist Gibbs-preserving operations whose exact simulation with thermal operations can require an up-front investment of infinite coherence or free energy resources, revealing an unbounded resource cost hidden in their treatment as thermodynamically free processes. Gibbs-preserving \textit{covariant} maps, on the other hand, can be implemented under thermal operations without the investment of coherence resources, and offer, by definition, a ``closer'' approximation to the set of thermal operations. 
Nevertheless,  we find that for every integer $n\ge 1$, finite real number $\Omega \ge 0$, and inverse temperature $0<\beta<\infty$, there exists an $n$-qutrit Gibbs-preserving covariant operation whose exact simulation under thermal operations requires an investment of one-shot work $W  \sim (n \beta^{-1} \ln 3 + \Omega)$, where $\Omega$ parameterizes the spectral width of the Hamiltonian---the difference between the largest and smallest energy eigenvalue. This free-energy cost corresponds to at least half of the free energy resources required to prepare the most athermal state of the thermodynamic system in question and can, in principle, be made arbitrarily large by engineering quantum systems with Hamiltonians with increasingly large spectral width.

\end{abstract}

\maketitle

\textit{Introduction.}--- Fundamental limits on the thermodynamic performance of any device, and how closely such limits can be approached, depend on the resources and controls available to an experimenter. In the quantum regime, resource theories of thermodynamics~\cite{Janzing2000Thermodynamic,Brandao2013RTathermality,Horodecki2013FundamentalLimitations,Brandao2015SecondLaws,Lostaglio2015Coherence,Ng2018,Lostaglio2019Review} provide a useful framework for making such assumptions explicit by specifying which states and operations are considered freely available, encoding which forms of control are taken for granted and which, by way of contrast, are treated as carrying a thermodynamic cost. 
The choice of free operations is set \textit{axiomatically}, and accordingly the physical relevance of the resulting theory is very much dependent on how reasonable we consider the chosen set of axioms.

A standard choice of free operations in resource theoretic treatments of thermodynamics are thermal operations~\cite{Janzing2000Thermodynamic,Horodecki2013FundamentalLimitations}, which allow an experimenter to couple the system of interest to a thermal bath using any energy-conserving unitary. This class of operations is operationally well motivated, yet difficult to characterize precisely owing to its constructive definition. Alternative classes of free operations, such as Gibbs-preserving operations~\cite{Faist2015GP_Outperform} and Gibbs-preserving covariant operations (\textit{a.k.a.}~enhanced thermal operations~\cite{Cwiklinski2015EnTo}) are mathematically simpler to work with and admit a complete characterization with semidefinite programs (SDPs)~\cite{Gour2018QuantumMaj}, yet key open question in the field, raised in Ref.~\cite{OQP}, has been to understand how well-grounded these operations are from a thermodynamic perspective.

\begin{figure}[t]
  \centering
   \includegraphics[width=0.45\textwidth]{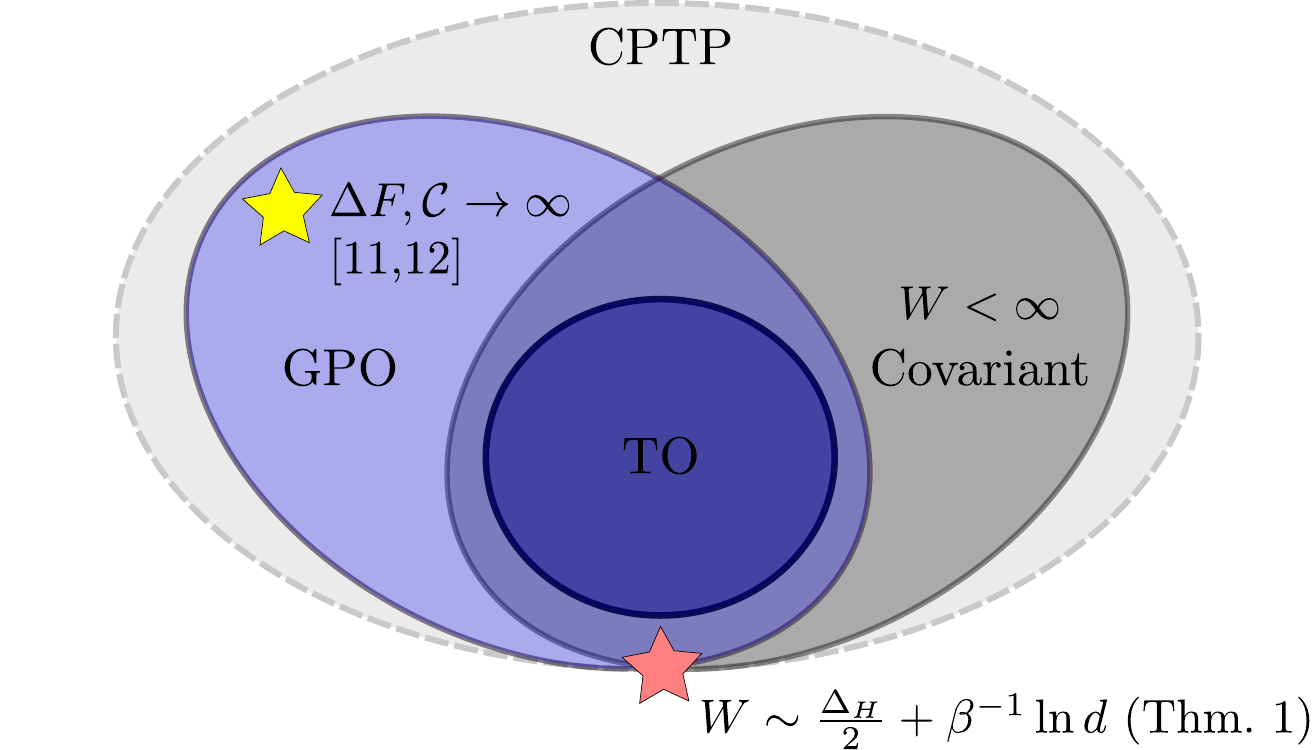}
  \caption{\textbf{One-shot simulation cost landscape.} When can we simulate simpler classes of free operations for thermodynamics under operationally-defined thermal operations (TO) with finite resources? Our main result (\thmref{thm:qutrit_family_bounds}) demonstrates that there exists a family (pink star) of Gibbs-preserving covariant maps---any point appearing in the intersection of the set of Gibbs-preserving operations (GPO) and covariant maps---which are extreme in the set of all completely positive and trace-preserving (CPTP) maps, whose minimal work cost $W$ of simulation under thermal operations scales linearly with the spectral width $\Delta_H$ of the Hamiltonian and logarithmically with the system dimension $d$, remaining finite for any covariant channel. This complements the results of Refs.~\cite{Tajima2025GPO_infinite_coherence,Tajima2025Universal}, who have shown that exact simulations of families of Gibbs-preserving operations (yellow star) can carry an infinite coherence $\C$ or free-energy  $\Delta F$ cost.
  }
   \label{fig:resource_gap}
\end{figure}

Recent work has revealed that there exist families of Gibbs-preserving operations whose simulation under thermal operations requires an infinite supply of coherence~\cite{Tajima2025GPO_infinite_coherence} or free energy resources~\cite{Tajima2025Universal} in the limit of exact implementation, which calls into question how sensible it is to consider Gibbs-preserving operations as thermodynamically free. In light of this, the class of Gibbs-preserving covariant operations, whose simulation does not require an investment of coherence resources~\cite{Marvian2012Phd,Lostaglio2015time-trans} and moreover, by definition, form a better approximation to the set of thermal operations (see \figref{fig:resource_gap}), offer a conceptually appealing alternative. Indeed, Gibbs-preserving covariant operations and thermal operations were previously conjectured to have identical state-conversion power up to an arbitrary degree of accuracy (e.g.~in~\cite{Cwiklinski2015EnTo,Lostaglio2019Review,Gour2022CoherenceThermo}). This conjecture holds for transformations between qubit systems~\cite{Cwiklinski2015EnTo}, in the framework of correlated catalysts~\cite{Shiraishi20252ndLaw,Shiraishi2025GPC}, for Gaussian operations in the continuous variable regime~\cite{Hu2026GaussianCov}, and for states which are block-diagonal in the energy eigenbasis, for which the state conversion structure for both classes is governed by thermomajorization~\cite{Horodecki2013FundamentalLimitations,Shiraishi2020d_majorization}. However, this conjecture was shown to be false in general for finite systems of dimension $d \ge 3$ by Ding et al.~\cite{Ding2021Gap}, who identified qutrit-to-qutrit state transformations achievable by Gibbs-preserving covariant maps that cannot be approximated arbitrarily well by any sequence of thermal operations, thus establishing a strict separation in the respective power of the two classes of operations.

The simulation of quantum channels under various classes of thermodynamically free processes has a rather long precedent~\cite{Faist2015InformationProcessing,Lostaglio2015time-trans,Faist2018WorkCost,Faist2019ThermodynamicCapacity,Faist2021ThermodynamicImplementations,Tajima2025GPO_infinite_coherence,Faist2026Universal}. 
In the single-shot regime, it was first shown in Ref.~\cite{Lostaglio2015time-trans} that supplying thermal operations with potentially infinite free-energy resources allows for the exact simulation of any time-covariant channel, the argument of which appeals to the existence of a covariant Stinespring dilation~\cite{Scutaro1979CovDilation,Marvian2012Phd} for any such channel, namely, that any time-covariant channel can be implemented with a globally energy conserving unitary and an athermality resource state $ \ket{0}^{\otimes n}$ for some $n \in \mathbb{N}$.
 This demonstrates that arbitrarily large free-energy resources constitute a \textit{sufficient} resource enabling the simulation of an arbitrary Gibbs-preserving covariant map with thermal operations.
 On the other hand, in Ref.~\cite{Lie2026InformationalEquilibrium} the authors present a remarkably simple information-theoretic argument demonstrating that implementing any Gibbs-preserving covariant map outside the set of thermal operations requires an ancillary resource carrying some non-zero non-equilibrium free energy. However, precisely how much free energy can be necessary has remained an open question.

In this work, we seek to address this question.
To place ourselves on a similar footing with the prior works~\cite{Tajima2025GPO_infinite_coherence,Tajima2025Universal} which study the \textit{up-front} resource cost of the broader class of Gibbs-preserving maps, here we focus our analysis on the up-front free energy investment that must be provided in the form of thermodynamic work to exactly or approximately simulate a given covariant or Gibbs-preserving covariant map under thermal operations---which themselves are assumed to be cost-free.
 In particular, this is in contrast to quantifying the \textit{net} amount of work which must be consumed over the course of the channel simulation, which has been studied for various classes of thermodynamically free operations in the prior works~\cite{Faist2015InformationProcessing,Faist2018WorkCost,Faist2019ThermodynamicCapacity,Faist2021ThermodynamicImplementations}, for the most part in the asymptotic regime. While both quantifications are worthy of study, we can motivate our definition with the example that a quantum channel whose implementation required an unbounded up-front supply of resources would not be overly practical, even if only a very small fraction of that resource were actually consumed. For a point of comparison, in the context of fault-tolerant quantum computing, we might care about both the minimal up-front supply $t$ of magic resource states $\ket{T}^{\otimes t}$ required to implement a given non-Clifford computation under stabilizer operations, as well as whether or not a large fraction of these magic states can be recycled at the end of the algorithm.

Our results provide a partial resolution to the covariant instance of the Open Quantum Problem~46~\cite{OQP}, which asks for the minimal resources needed to implement Gibbs-preserving maps with thermal operations in a single-shot. For any subset of covariant channels, we show that the minimal work cost is always finite, having a uniform upper bound of $2\beta^{-1}\ln d+\Delta_H$---where $\beta$ is the inverse temperature, $d$ is the dimension of the thermodynamic system, and $\Delta_H$ is the gap between largest and smallest energy eigenvalues of its Hamiltonian---regardless of the implementation error. The proof of this upper bound adapts established techniques from the literature~\cite{Faist2021ThermodynamicImplementations,Chen2026TTR}, which themselves leverage convenient representations of covariant channels~\cite{Marvian2012Phd}. Our main new technical contribution is to provide a family of Gibbs-preserving covariant maps which have a lower bound scaling that matches this upper bound, up to a constant factor of $1/2$.
This implies that the exact or approximate simulation cost of implementing Gibbs-preserving covariant maps on a fixed system held at a fixed temperature can require an arbitrarily large initial free-energy investment, by tuning the spectral width of the Hamiltonian to be arbitrarily large. 
Our findings for subsets of free operations which are covariant paint a markedly different picture than that which is obtained for the broader class of Gibbs-preserving maps, whose implementation cost can diverge for a fixed system as the error vanishes~\cite{Tajima2025GPO_infinite_coherence,Tajima2025Universal}.
Our results thus complement those of Refs.~\cite{Tajima2025GPO_infinite_coherence,Tajima2025Universal}, which, taken together, help map out where we do and do not expect unwieldy hidden resource costs to arise within resource-theoretic treatments of thermodynamics beyond thermal operations (see \figref{fig:resource_gap}).

\textit{Preliminaries.}--- Throughout this work we restrict our attention to finite-dimensional quantum systems and finite inverse temperatures $\beta =(k_B T)^{-1}$, such that $0<\beta <\infty$, where $k_B$ is the Boltzmann constant and $T$ is the temperature. The physical systems $S$ we consider are equipped with a Hamiltonian $H_S \coloneqq \sum_{k=0}^{d-1} E_k \ketbra{k}_S$, where each $\ket{k}_S$ is an energy eigenvector with eigenenergy $E_k$ and $d$ is the dimension of the system $S$. We write $E_{\max}$ and $E_{\min}$ to denote the largest and smallest eigenvalues of $H_S$, respectively, and $\Delta_{H_S}\coloneqq E_{\max}-E_{\min}$ for its spectral width.
Moreover, we shall assume that the state of thermal equilibrium of the system $S$ held at inverse temperature $\beta$ is given by the thermal Gibbs state $\tau^\beta_S \coloneqq (Z_S^\beta)^{-1} e^{-\beta H_S}$, where $Z_S^\beta\coloneqq \tr(e^{-\beta H_S})$ is the partition function. 

We consider several subclasses of the set of quantum channels---that is, completely positive trace preserving (CPTP) linear maps---from bounded linear operators on some finite-dimensional Hilbert space $\H_S$ to those on $\H_{S'}$, which, for a channel $\E$, we write compactly as $\E_{S \rightarrow S'}$ and $\E_S \coloneqq \E_{S \rightarrow S}$. Firstly, a \textit{thermal operation} is always defined with respect to some fixed inverse temperature $\beta$ and consists of any composition of the following elementary operations: \textit{(i)} preparing any bath subsystem $B$ in its thermal Gibbs state $\tau_B^\beta$, \textit{(ii)} implementing any energy-conserving unitary, and \textit{(iii)} tracing over (i.e., ignoring) any subsystem with a well-defined Hamiltonian. In particular, a channel $\E_{S \rightarrow S}$ is in the set of thermal operations, $ \mathbb{O}_{\operatorname{TO}}$, if
there exists a bath system $B$ with Hamiltonian $H_B$ and an energy-conserving unitary channel $\U_{SB}(\cdot) =U_{SB}(\cdot)U^\dagger_{SB}$ such that
\begin{align} \label{eq:thermal_operations}
    \E(\rho_S) = \tr_B \left[ \U_{SB}  \left(\rho_S \otimes \tau^\beta_B\right)  \right] , 
\end{align}
where $[U_{SB}, H_{SB}]=0$ and $H_{SB} = H_S  + H_B$. A channel $\E_{S \rightarrow S} $ is called \textit{Gibbs-preserving} whenever it fixes the Gibbs state, namely, $\E(\tau^\beta_S) = \tau^\beta_{S}$. On the other hand, a channel  $\E_{S \rightarrow S} $ is called time-translation covariant with respect to the generating Hamiltonian $H_S$ of the system $S$, or here simply just \textit{covariant}, whenever
\begin{align} \label{eq:cov}
    \E\left(e^{-iH_{S} t}(\cdot) e^{iH_{S} t}\right)= e^{-iH_{S} t} \E(\cdot) e^{iH_{S} t},
\end{align}
for all times $t \in \mathbb{R}$. We will repeatedly use the following equivalent characterization: a channel $\mathcal E$ is time-translation covariant if and only if it admits a Kraus representation $\{K_i\}_i$ satisfying~\cite{Marvian2016quantifycoherence}
\begin{align} \label{eq:Hamiltonian_commutator_cov_Kraus}
    [H_S, K_i] = \omega_i K_i, 
\end{align}
for all $i$ and for some collection of real-valued coefficients $\{\omega_i\}_i$ which form a subset of the set of transition frequencies in the Hamiltonian $H_S$ (the so-called \textit{Bohr spectrum}~\cite{Lostaglio2019Review} of $H_S$). 
The set of \textit{Gibbs-preserving covariant} operations then is the set of all operations which are both Gibbs-preserving and covariant.

Finally, we note that the set of quantum channels is convex and compact, and hence has extreme points, called \textit{extreme channels}, which cannot be written as a (non-trivial) convex combination with any other channel.
A channel $\E$ with linearly independent Kraus operators $\{K_i\}_i$ is extreme if and only if the set of operators $\{K_i^\dagger K_j\}_{i,j}$ is linearly independent~\cite{Choi1975,Landau1993Birkhoff}, namely,
\begin{align} \label{eq:K_linear_independence}
    \sum_{i,j} c_{ij }K_i^\dagger K_j=0 \quad \implies \quad c_{ij}= 0, \forall i,j.
\end{align}
The proof of our main result will exploit the subset of  time-covariant extreme channels with a Kraus decomposition satisfying both \eqref{eq:Hamiltonian_commutator_cov_Kraus} and \eqref{eq:K_linear_independence}.

\textit{Single-shot work cost}.--- The key object of study in this paper will be the minimal one-shot work that must be invested to prepare an ancillary resource, $\eta_A$, which, in conjunction with thermal operations, allows for the simulation of a channel $\Lambda$ outside of the set of thermal operations. In this context, we assume that implementing any thermal operation does not carry any thermodynamic cost. Moreover, since our focus is on free energy resources rather than coherence, we restrict\footnote{We note that this assumption for us is in fact without loss of generality. Since our focus of attention is on the simulation of \textit{time-translation covariant} channels with thermal operations, it follows that replacing any coherent resource $\eta_{\rm coh}$ with the dephased variant $\D(\eta_{\rm coh})$---where $\D$ is the channel that dephases in the energy eigenbasis---cannot increase the free-energy cost. Formally, $\norm{\T(\cdot\otimes\eta_{\rm coh})-\Phi}_\diamond\le\varepsilon$ implies $\norm{\T[\cdot\otimes \D(\eta_{\rm coh})]-\Phi}_\diamond\le\varepsilon$ for any time-covariant target channel $\Phi$ and thermal operation $\T$, and indeed $D_{\max}(\D(\eta_{\rm coh})\Vert\tau^\beta)\le D_{\max}(\eta_{\rm coh}\Vert\tau^\beta)$.} our attention to quasi-classical athermality resource states $\eta_A$, namely, those which are block diagonal in the energy eigenbasis $[\eta_A, H_A]=0$.

One way of modeling work exchanges with a quantum thermodynamic system of interest $A$ is via the introduction of an additional qubit work-bit~\cite{Horodecki2013FundamentalLimitations} system $W$ with Hamiltonian $H_W= w \ketbra{w}_W$ whose role is to act as an energy storage system: allowing for the extraction of energy from, or injection of energy into, the primary thermodynamic system of interest. In particular, discharging the battery from its excited state $\ket{w}$ to its ground state $\ket{0}$ supplies the quantity of energy $w = \tr(\ketbra{w}H_W) - \tr(\ketbra{0}H_W)$. The minimal deterministic work cost $w$ of preparing a target athermality resource state $\eta_A$ under thermal operations, represented by the transition:
\begin{align}
   \label{eq:work_of_formation_transition} \tau_A^\beta\otimes\ketbra{w}_W \rightarrow \eta_A\otimes\ketbra{0}_W,
\end{align}
is called the \textit{work of formation}. 
For quasi-classical states $\eta_A$ a result from the seminal work~\cite{Horodecki2013FundamentalLimitations} is that the work of formation can be quantified,
allowing for a degree of inaccuracy $\norm{\tilde{\eta} - \eta}_1 \le \delta$ in the preparation of the target state $\eta$ in \eqref{eq:work_of_formation_transition}, by the quantity
\begin{align} \label{eq:approx_wof}
    W_{\rm form}^\delta( \eta) = \beta^{-1 } \inf_{\norm{\tilde{\eta} - \eta}_1 \le \delta } D_{\max} (\tilde{\eta}|| \tau^\beta),
\end{align}
where $D_{\max} (\eta || \tau^\beta) \coloneqq \ln \min \{\lambda \, | \, \eta \le \lambda \tau^\beta \}$ is the \textit{max-relative entropy}~\cite{Datta2009MinRelEntropy} between the states $\eta$ and $\tau^\beta$ and throughout logarithms are natural and $0<\beta<\infty$. To simplify the presentation of results, we shall focus our attention on the $\delta \rightarrow 0$ limit of this quantity, namely $W_{\rm form} (\eta) = \beta^{-1} D_{\max} (\eta || \tau^\beta)$. However, it turns out that our results can readily be extended to the case where we also account for a degree of error $\delta> 0 $ in the state preparation process, details of which can be found in the Supplemental Material~IV.

In this work, we quantify channel implementation error using the \textit{diamond norm distance}~\cite{Watrous2018TQI}, which, between the channels $\Phi_{S \rightarrow S'}$ and $\Psi_{S \rightarrow S'}$, is defined as 
\begin{align}
    \norm{\Phi - \Psi}_\diamond = \max_\rho \norm{\mathrm{id} \otimes \Phi(\rho) - \mathrm{id} \otimes \Psi(\rho)}_1,
\end{align}
where the maximization is performed over all bipartite states $\rho_{RS}$ on $\mathcal H_{R} \otimes\mathcal H_S$ with $R \simeq S$ and $\norm{X}_1 \coloneqq \tr \sqrt{X^\dagger X} $ is the trace norm. We shall use the notation $\Phi(\cdot)  \approx_\varepsilon \Psi(\cdot)$ to denote that $\norm{\Phi - \Psi}_\diamond \le \varepsilon$. 

With these definitions in hand, we can now define the minimal one-shot work cost $ W^\varepsilon$ of simulating the channel $\Lambda_{S\rightarrow S} $ up to error $\varepsilon$ under thermal operations according to
\begin{align} \label{eq:Wsim}
     W^\varepsilon(\Lambda) \coloneqq \inf_{\T \in \mathbb{O}_{\operatorname{TO}}} \{ W_{\rm form} (\eta) \, | \, \Lambda(\cdot) \approx_\varepsilon \T(\cdot \otimes \eta) \},
\end{align}
where the optimization is performed over all ancillary density matrices $\eta$ on $\H_A$ such that $[\eta_A, H_A]=0$, finite-dimensional Hilbert spaces $\H_A$, Hamiltonians $H_A$, and thermal operations $\T_{SA \rightarrow S}$. 
In words, $W^\varepsilon(\Lambda) $ quantifies the minimal one-shot work required to prepare an ancillary quasi-classical athermality resource state $\eta$, which, in conjunction with thermal operations, realizes an $\varepsilon$-approximation of the target channel $\Lambda$. 
A particular case of interest is the one-shot \textit{exact} work cost of simulating $\Lambda$ under thermal operations:
\begin{align}
    W(\Lambda)\coloneqq W^{(\varepsilon=0)}(\Lambda),
\end{align} namely \eqref{eq:Wsim} with $\varepsilon=0$.

Finally, we might be concerned that our results are simply an artifact of our chosen free energy measure $D_{\max}$. However, in the End Matter, we show that our exact implementation results remain unchanged if we replace our chosen resource measure $W_{\rm form}(\eta)$ of the resource state $\eta$ with any one of the family of generalized $\alpha$-free energy resource monotones~\cite{Brandao2015SecondLaws}, for any $\alpha \in [0,\infty]$:
\begin{align}
    \Delta F_\alpha (\eta) \coloneqq F_\alpha (\eta) - F_\alpha(\tau^\beta)  ,
\end{align}
 where $F_\alpha(\rho) \coloneqq \beta^{-1} D_\alpha (\rho || \tau^\beta)  - \beta^{-1} \ln Z^\beta $ and $D_\alpha(\cdot || \cdot)$ is the $\alpha$-Rényi divergence. Notice that the distance from thermal equilibrium measured by $\Delta F_\alpha (\eta)=\beta^{-1} D_\alpha (\eta || \tau^\beta) $ coincides with the exact work of formation $W_{\rm form }(\eta)$ for the special case of $\alpha \rightarrow \infty$.

\textit{Upper bounds for covariant channels}.---
To begin, let us consider the work cost, quantified by Eq.~\eqref{eq:Wsim}, of simulating the more general class of time-covariant channels. 
Firstly, consider a quantum system $S$ of dimension $d$ and equipped with Hamiltonian $H_S$. Then the single-shot work cost of simulating any time-translation covariant
channel $\Phi_{S\to S}$ admits the following uniform upper bound
\begin{align} \label{eq:upper_bound_work_cov}
   W^\varepsilon(\Phi) \le  W(\Phi)
    \le 2\beta^{-1}\ln d+ \Delta_{H_S},
\end{align}
where the first inequality follows from the fact that any exact implementation is also an $\varepsilon$-implementation, whereas the second inequality is proven in the Supplemental Material~I, which leverages the proof strategy given in Refs.~\cite{Faist2021ThermodynamicImplementations,Chen2026TTR}.

Since all Gibbs-preserving covariant operations are time-translation covariant, \eqref{eq:upper_bound_work_cov} forms a valid upper bound on any such operation. In particular, this establishes a \textit{finite} upper bound on the single-shot work cost for all finite temperatures $T$ and finite-dimensional systems $S$, whose Hamiltonians have finite spectral width $\Delta_H$. This is markedly different from the findings of the works~\cite{Tajima2025GPO_infinite_coherence,Tajima2025Universal}, which show that the coherence and free-energy cost of implementing Gibbs-preserving operations can diverge in the limit of exact implementation, for systems whose dimension and energy spectrum are fixed. 

In what follows, we will construct time-covariant channels which are also Gibbs-preserving for which we also have a lower bound which matches the scaling provided in \eqref{eq:upper_bound_work_cov}.
In particular, we shall leverage the following lemma, which provides a characterization of the minimal work cost of exactly implementing a subset of covariant extreme channels with thermal operations.

\begin{lemma} \label{lem:extremel_exact_statement} Let $\Phi_{S \rightarrow S}$ be a quantum channel with Kraus operators $\{ K_i\}_{i=1}^m$ such that $[H_S,K_i]=\omega_i K_i$ for all $i\in[m]$, $\omega_i = 0$ for some $i \in [m]$, and the set of operators $\{K_i^\dagger K_j\}_{i,j=1}^m$ is linearly independent. Then the minimal work cost of exactly simulating $\Phi$ under thermal operations is
\begin{align}
    W (\Phi) = \beta^{-1} \ln Z_\Phi,
\end{align}
where we have defined $Z_\Phi \coloneqq \sum_{i=1}^m e^{\beta \omega_i}$.
\end{lemma}
In the next section, we will construct a family of Gibbs-preserving covariant operations with Kraus operators satisfying the assumptions of this lemma.

\textit{A family of generalized Landau--Streater channels.}---
Let us introduce the following family of $n$-qutrit channels which generalize the class of single qutrit spin-$1$ Landau--Streater channels~\cite{Landau1993Birkhoff,Filippov2019LandauStreater}.
First, for any finite $\Omega \ge 0$, consider the single qutrit system $Q$ with Hamiltonian
\begin{align} \label{eq:qutrit Hamiltonian}
    H_Q=\Omega \left(\ketbra{1} +2\ketbra{2}\right),
\end{align}
and assume that $Q$ is held at some fixed inverse temperature $0 < \beta <\infty$. A physical realization of a qutrit system with Hamiltonian $H_Q$ is provided, for instance, by the ground-state spin
triplet of a nitrogen-vacancy (NV) center in diamond, whose three levels can be made equally spaced by applying an axial magnetic field~\cite{Doherty2013NV}.
Letting $x\coloneqq e^{-\beta\Omega}$ we introduce the following qutrit-to-qutrit Gibbs-preserving covariant channel:
\begin{align}
    \mathcal Q_\Omega(\rho)
    \coloneqq\sum_{s\in\{0,+,-\}}A_s\rho A_s^\dagger,
    \label{eq:Q_DELTA}
\end{align}
defined in terms of the following three Kraus operators:
\begin{align}
   A_0&\coloneqq \frac{\ketbra{0}
             -\sqrt{x}\ketbra{2}}{\sqrt{1+x}}, 
    \notag\\
    A_+
    &\coloneqq\sqrt{\frac{x}{1+x}}  \bigl(\ketbra{1}{0}+\ketbra{2}{1}\bigr), \quad A_- \coloneqq A_+^\dagger /\sqrt{x}.
    \label{eq:Q_DELTA_Kraus}
\end{align}
For the special case where $\Omega = 0$, the Hamiltonian $H_Q =0$ is trivial, covariance ceases to provide any additional constraints and the Gibbs state of the system is the maximally mixed state. Gibbs-preserving covariant maps thus coincide with the set of unital channels in this regime, namely, those channels with the identity matrix as a fixed point, while thermal operations coincide with the class of noisy operations~\cite{Horodecki2003Noisy}. 
For $\Omega=0$, the qutrit channel $\mathcal Q_\Omega$ introduced in \eqref{eq:Q_DELTA} reduces to the spin-$1$
Landau--Streater channel~\cite{Landau1993Birkhoff,Filippov2019LandauStreater},
\begin{align} \label{eq:Landaur_streater_qutrit}
    \mathcal Q_0(\rho)
    =\frac{1}{2}\sum_{\alpha\in\{x,y,z\}}J_\alpha\rho J_\alpha,
\end{align}
where $J_x \coloneqq (A_+ + A_-)$, $J_y \coloneqq i(A_+ - A_-)$, and $J_z \coloneqq \sqrt{2} A_0$ can be identified as generators of the $\mathfrak{su}(2)$ algebra acting on a qutrit Hilbert space.
This channel is provided in Ref.~\cite{Landau1993Birkhoff} as an example of a unital channel which cannot be written as a convex combination of unitary channels\footnote{That is, $\mathcal Q_0$ is a $d=3$ instance of the failure of the quantum analogue of Birkhoff's theorem, which fails in every dimension $d\ge3$~\cite{KummererMaassen1987,Landau1993Birkhoff}.}. 
Most importantly for us, this channel is unitarily equivalent to the Werner--Holevo channel~\cite{HolevoWerner} (see, e.g., Ref.~\cite{Filippov2019LandauStreater}), from which it follows that the unital channel $\mathcal Q_0$ cannot be approximated by any sequence of noisy operations~\cite{Haagerup2011,Haagerup2015AsymptoticFactorizable}.

We can readily verify that $\mathcal Q_\Omega$  fixes the Gibbs state $\tau_Q^\beta$ and has Kraus operators which satisfy:
\begin{align}
    [H_Q,A_0]=0,
    \qquad
    [H_Q,A_\pm]=\pm  \Omega \mkern1mu A_\pm,
\end{align}
and hence $\mathcal Q_\Omega$ is a Gibbs-preserving covariant operation.
Moreover, as we confirm in the Supplemental Material~III, all nine products in the set $\{A_i^\dagger A_j\}_{i,j \in \{0,+,-\}}$ are linearly independent, implying that $\mathcal Q_\Omega$ is extreme in the convex set of quantum channels. Therefore, as an immediate application of \lemref{lem:extremel_exact_statement} we find that the exact work cost of simulating the single qutrit Gibbs-preserving covariant channel $\mathcal Q_\Omega$ under thermal operations is given by
\begin{align}
    W (\mathcal Q_\Omega) = \frac{\Delta_{H_Q}}{2} + \beta^{-1} \ln Z_Q^\beta,
\end{align}
where $Z_Q^\beta\in(1,3]$ is the partition function and we have identified $\Delta_{H_Q}=2\Omega$.
Thus, for constant temperature and $\Omega >0$, the quantity $ W (\mathcal Q_\Omega)$ scales linearly with the spectral width $\Delta_{H_Q}$ of the qutrit Hamiltonian, while for $\Omega =0$ we have $W(\mathcal Q_0) = \beta^{-1} \ln 3$.
Motivated by the objective of obtaining a scaling which matches that of our universal upper bound for covariant channels in \eqref{eq:upper_bound_work_cov}, we introduce the following $n$-qutrit composite channel 
\begin{align}
    \Gamma^{\Omega}_n
    \coloneqq
    \mathcal Q_\Omega\otimes
    \mathcal Q_0^{\otimes(n-1)},
    \label{eq:LS_product_family}
\end{align}
where we assume that the first qutrit has Hamiltonian $H_Q$ defined in \eqref{eq:qutrit Hamiltonian}, while the remaining
$(n-1)$ qutrits have trivial Hamiltonians.
We are now in a position to present our main result, which establishes robust upper and lower bounds on the one-shot work cost of simulating this family of $n$-qutrit channels under thermal operations, which match in the limit of vanishing implementation error.

\begin{restatable}{theorem}{workcost}
\label{thm:qutrit_family_bounds}
Fix $0<\beta<\infty$, an integer $n\ge 1$ and a real number $\Omega\ge 0$.
Let $S$ be a system of $n$ qutrits, of dimension $d=3^n$, with Hamiltonian
$H_S \coloneqq \Omega\left(\ketbra{1}+2\ketbra{2}\right)\otimes\id^{\otimes(n-1)}$
and partition function $Z_S^\beta \coloneqq \tr(e^{-\beta H_S})$.
Then the Gibbs-preserving covariant channel $\Gamma\coloneqq\Gamma_n^\Omega$
defined in \eqref{eq:LS_product_family} has an exact simulation cost of
  \begin{align}
      W(\Gamma) = \Omega + \beta^{-1}\ln Z_S^\beta .
      \label{eq:exact_work_qutrits}
  \end{align}
Moreover, for every $0\le\varepsilon< e^{-2\beta\Omega}/(4d^6)$, the approximate cost of simulating $\Gamma$ is bounded as
  \begin{align}
      W(\Gamma) - f(\varepsilon)
      \;\le\; W^\varepsilon(\Gamma) \;\le\;
      W(\Gamma) -  g(\varepsilon),
      \label{eq:corollary_bounds_explicit}
  \end{align}
where $ f(\varepsilon) \coloneqq \beta^{-1} \ln (1-2d^3e^{\beta\Omega} \sqrt\varepsilon )^{-1}$ and $g(\varepsilon) \coloneqq  \beta^{-1} \ln(1-\varepsilon/2)^{-1}$. 
  In particular, $W^\varepsilon(\Gamma)\to W(\Gamma)$ as $\varepsilon\to 0^+$.
\end{restatable}

The statement for the exact cost in \eqref{eq:exact_work_qutrits} follows as a consequence of \lemref{lem:extremel_exact_statement}. The robustness statement in \eqref{eq:corollary_bounds_explicit}, whose proof is more involved, is given in Supplemental Material~II--III.

The admissible window of error tolerance in \thmref{thm:qutrit_family_bounds} is narrow, shrinking exponentially with $n$ and $\beta\Omega$. However, it is the result of a crude estimate of how close the Kraus products of the channel $\Gamma_n^\Omega$ come to linear dependence (Supplemental Material~III) and is unlikely to be tight. Nevertheless, the robust statement in Eq.~\eqref{eq:corollary_bounds_explicit} shows that $W^\varepsilon(\Gamma)$ is continuous at $\varepsilon=0$, that is, arbitrarily accurate simulations require essentially the same up-front work as exact ones. Crucially, this means that the work cost in \eqref{eq:exact_work_qutrits} is not simply an artifact of demanding perfect simulation.

The exact work cost of simulating the $n$-qutrit channel given in \eqref{eq:exact_work_qutrits} of \thmref{thm:qutrit_family_bounds} can be equivalently recast as
\begin{align}
    W(\Gamma^\Omega_n) = \frac{\Delta_{H_S}}{2}+ n \beta^{-1} \ln  3 - C,
\end{align}
where $C \coloneqq \beta^{-1} \ln (3/Z_Q^\beta)$ is a non-negative constant in the range $ 0 \le C < \beta^{-1} \ln 3$. 
We can therefore conclude that the exact work cost of our generalized Landau--Streater family saturates the scaling of the universal upper bound in~\eqref{eq:upper_bound_work_cov} up to constant factors. 

To further elucidate this result, we introduce a natural athermality benchmark. In particular, for any fixed inverse temperature $0<\beta<\infty$ we define the \textit{maximal athermality content} of the thermodynamic system $S$ for any choice of $\alpha \in [0,\infty]$ as:
\begin{align} \label{eq:free_energy_content}
    \mathcal A(S)
\coloneqq\beta^{-1}\max_{\rho_S}D_\alpha(\rho_S\Vert\tau_S^\beta)
    =E_{\max}+\beta^{-1}\ln Z_S^\beta ,
\end{align}
where $E_{\max}$ the largest energy eigenvalue  of $H_S$ corresponding to the eigenvector $\ket{E_{\max}}_S$. Operationally, this quantity coincides with the work of formation of the maximal quasi-classical athermality resource state $\ket{E_{\max}}_S$~\cite{Horodecki2013FundamentalLimitations,Faist2021ThermodynamicImplementations}. Comparing \eqref{eq:free_energy_content} to the expression for the work cost of simulating the generalized Landau-Streater channel, $\Gamma_n^\Omega$, in \thmref{thm:qutrit_family_bounds} immediately yields the bounds:
\begin{align}
 \frac{1}{2} \A(S) \le   W(\Gamma_n^\Omega) \le \mathcal A(S),
\end{align}
for every $n\ge1$ and $\Omega\ge 0$. Therefore, the physical content established by \thmref{thm:qutrit_family_bounds} is that simulating any of the generalized Landau--Streater channels with thermal operations requires an up-front work investment of at least half the maximal athermality content of the system.

A comment on the relation to prior work is in order. 
For the special case of trivial Hamiltonian $H_S=0$, we recall that Gibbs-preserving covariant channels are unital channels, whereas thermal operations correspond to noisy
operations. In this setting,
Ref.~\cite{Faist2015InformationProcessing} provides a dimension-independent upper bound on the \textit{net} work cost of implementing unital channels with noisy operations, scaling as $\sim \! \ln(1/\varepsilon)$ (measured in nats) in the implementation error $\varepsilon$ and hence diverging as $\varepsilon\to0$. As discussed in
Ref.~\cite{Tajima2025GPO_infinite_coherence}, without a matching lower bound it has remained unclear whether this divergence is necessary or whether
alternative implementations can achieve a finite cost in the zero-error limit. Our results can shed some light on this question. Since every channel is
covariant when $H_S=0$, setting $\Delta_{H_S}=0$ in
\eqref{eq:upper_bound_work_cov} shows that \textit{any} channel can be implemented exactly with noisy operations given an up-front purity investment of at most $2\ln d$ nats (equivalent to a work cost of $2\beta^{-1}\ln d$ at temperature $T$). Provided net expenditure is accounted for with the same
battery and preparation conventions, this investment also bounds the net cost, since recovering work can only reduce the overall expenditure. Hence, for systems of fixed dimension, the optimal net cost does not diverge in the limit of exact implementation. 
Finally, applied to this setting, \thmref{thm:qutrit_family_bounds} provides unital channels, $\Gamma_n^0=\mathcal Q_0^{\otimes n}$, whose exact simulation with noisy operations requires exactly $\ln d$ nats of up-front purity investment.

\textit{Conclusion.}--- We have established the existence of Gibbs-preserving covariant channels whose implementation with thermal operations requires an arbitrarily large investment of single-shot thermodynamic work, a surprising result given that until recently~\cite{Ding2021Gap} these two classes of operations were conjectured to be equally powerful. These findings can now be taken into account when considering a preferred choice of free operations when defining a resource theory for thermodynamics. In doing so, we have made progress in our growing understanding~\cite{Cwiklinski2015EnTo,Lostaglio2015Coherence,Ding2021Gap,Shiraishi20252ndLaw} of the gap between thermal operations and Gibbs-preserving covariant operations, which has been a major open problem in quantum thermodynamics.

In this work, we have focused our attention on the up-front work cost of preparing athermality resource states which allow us to promote thermal operations to a family of costly Gibbs-preserving covariant channels. As discussed previously, this investment need not coincide with the net work expenditure, since part of the resource may be recovered after implementation. In fact, in the asymptotic regime the net work cost per copy of simulating a covariant channel with thermal operations is given by its thermodynamic capacity~\cite{Faist2019ThermodynamicCapacity}, which vanishes for any Gibbs-preserving channel.
A natural avenue for future study would therefore be to determine whether this net work cost of simulating Gibbs-preserving covariant maps can be arbitrarily large, or even strictly positive, in the single-shot regime. An analogous question in relation to the findings of the work~\cite{Tajima2025GPO_infinite_coherence} is whether there exist Gibbs-preserving operations which require the net consumption of infinite coherence resources, or whether a significant quantity of coherence can always be recycled (cf. Ref.~\cite{Diaz2018usingreusing}).

\textit{Acknowledgements.}--- RA would like to thank Chung-Yun Hsieh for insightful comments on an early version of this manuscript.
RA is supported by a Juan de la Cierva postdoctoral contract (JDC2024-055576-I), funded by MICIU/AEI/10.13039/501100011033 and by ESF+. We acknowledge funding from the Ministry of Science and Innovation, the Ministry of Universities, the Ministry for Digital Transformation and of Civil Service, and AEI (10.13039/501100011033) of the Spanish Government through project PID2024-162155OB-I00

\textit{AI Statement}.---  ChatGPT was used to help upgrade our exact statement in Theorem~1 to the approximate version (whose proof is detailed in Supplemental Material II-III), while the final proof was checked and reorganized by the author. ChatGPT was also used for assistance with literature review and for proof-reading. Other technical proofs, paper concept, and the writing of the paper are due to the author.

%%%%% Temporary for supplemental material
\let\SavedAddContentsLine\addcontentsline
\renewcommand{\addcontentsline}[3]{}
%%%% 

\bibliographystyle{apsrev4-2} 
\bibliography{bibliog}  

%%%%% Temporary for supplemental material
\let\addcontentsline\SavedAddContentsLine
%%%%%%%%%

\newpage

\newpage 

\clearpage

\onecolumngrid 

\begin{center}
  \large\bfseries End Matter
\end{center}
\vspace{3mm}

\twocolumngrid

\textit{The exact free energy cost of simulating covariant extreme channels}.---
Here we analyze the minimal exact free-energy resources associated with quasi-classical athermality resource states $\eta$, i.e., those satisfying $[\eta,H]=0$, which in conjunction with thermal operations allow for the implementation of a given time-covariant channel $\Phi$. While \lemref{lem:extremel_exact_statement} of the main text follows by taking the $\varepsilon=0$ case of \lemref{lemma:extreme_cov_bounds} provided in the Supplemental Material~II, to give a flavor for the proof method it is instructive to provide a standalone proof of the exact statement before generalizing.

The proof of the exact statement is actually the same for any one of the family of \textit{$\alpha$-Rényi divergences}, $D_\alpha(\sigma\Vert\tau)$, between the states $\sigma$ and $\tau$. By assumption, the resource states we consider are block-diagonal in the energy eigenbasis, and thus $\eta_A$ and $\tau_A^\beta$ must share a common eigenbasis $\{\ket{i}\}_i$ for which we can write
\begin{align}
    \eta_A \coloneqq \sum_i p_i \ketbra{i}_A, \quad \tau_A^\beta \coloneqq \sum_i q_i \ketbra{i}_A.
\end{align}
For two such states $\eta$ and $\tau^\beta$, we can define the \textit{$\alpha$-Rényi divergences} as
\begin{align}
    D_\alpha(\eta \Vert \tau^\beta)
    &=
    \frac{1}{\alpha-1}
    \ln\sum_jp_j^\alpha q_j^{1-\alpha}, \quad \alpha \in (0,1) \cup (1 ,\infty)
   \notag \\
    D_1(\eta\Vert \tau^\beta)&=\sum_jp_j\ln(p_j/q_j),\notag \\
    D_0(\eta\Vert \tau^\beta)&=-\ln\sum_{j:p_j>0}q_j,
   \notag \\
    D_\infty(\eta\Vert \tau^\beta)&=\ln\max_j(p_j/q_j). \label{eq:alpha_renyi_divergences}
\end{align}

These constitute known measures of quasi-classical athermality, and they relate to the generalized $\alpha$-free energies $F_\alpha(\rho) \coloneqq \beta^{-1}D_\alpha(\rho|| \tau^\beta) - \beta^{-1} \ln Z^\beta$ introduced in Ref.~\cite{Brandao2015SecondLaws} as
\begin{align}
\beta^{-1} D_\alpha(\eta\Vert\tau^\beta)=   F_\alpha(\eta) - F_\alpha (\tau^\beta) = \Delta F_\alpha (\eta).
\end{align}
For $\alpha\in[0,\infty]$, we define
\begin{align}\label{eq:work_alpha}
 \Delta  \F_\alpha(\Phi)
    \coloneqq
    \inf_{\substack{
        A,H_A,\eta_A,\,
        \mathcal T_{SA\to S}\in\mathbb{O}_{\operatorname{TO}}\\
        [\eta_A,H_A]=0\\
        \mathcal T(\,\cdot\,\otimes\eta_A)=\Phi
    }}
    \beta^{-1}D_\alpha(\eta_A\Vert\tau_A^\beta),
\end{align}
where the infimum is performed over the same tuple of quantum objects as the optimization problem given in \eqref{eq:Wsim} of the main text.
Importantly, we can identify $ D_{\max}(\eta \Vert \tau^\beta)=D_\infty (\eta \Vert \tau^\beta)$, and hence $\Delta \F_\infty (\Phi) = W(\Phi)$. Therefore, the following more general result establishes \lemref{lem:extremel_exact_statement} of the main text as the special $\alpha \rightarrow \infty$ case.

\begin{lemma} 
\label{lem:extremel_exact_statement_alpha}
Let $S$ be a quantum system with Hamiltonian $H_S$ and fix $0<\beta<\infty$. Moreover, let $\Phi_{S\to S}$ have
Kraus operators $\{K_i\}_{i=1}^m$ satisfying $[H_S,K_i]=\omega_iK_i$.
Suppose that $\{K_i^\dagger K_j\}_{i,j=1}^m$ is
linearly independent and that $\omega_{i_0}=0$
for some $i_0$.
Then, for every $\alpha\in[0,\infty]$:
\begin{align}\label{eq:Delta_F_alpha(Phi)}
    \Delta \F_\alpha(\Phi)
    =
    \beta^{-1}\ln Z_\Phi,
    \qquad
    Z_\Phi\coloneqq\sum_i e^{\beta\omega_i}.
\end{align}
\end{lemma}

We proceed by first constructing an implementation attaining the claimed cost establishing an upper bound on $ \Delta \F_\alpha \le  \beta^{-1}\ln Z_\Phi$ for all $\alpha \in[0,\infty]$. We subsequently show that every exact implementation has at least this cost, which provides a matching lower bound on $ \Delta \F_\alpha \ge  \beta^{-1}\ln Z_\Phi$ for all $\alpha \in[0,\infty]$, which together with the upper bound yields \eqref{eq:Delta_F_alpha(Phi)}.

\begin{proof}[Proof of upper bound.]
Construct an $m$-dimensional ancilla $A$ with Hamiltonian $H_A=-\sum_i\omega_i\ketbra{i}_A$,
such that, by assumption we have $H_A \ket{i_0}=0$. Let $  \eta_A^*\coloneqq \ketbra{i_0}$.
Then we define the following partial isometry on
$\mathcal H_S\otimes\operatorname{span}\{|i_0\rangle\}$, in terms of the Kraus operators $\{K_i\}_i$ of $\Phi$, as
\begin{align}
V \coloneqq \sum_i K_i \otimes \ketbra{i}{i_0} ; \qquad V^\dagger V = \id_S \otimes \ketbra{i_0}_A,
    \label{eq:renyi_exact_isometry}
\end{align}
where the second equality follows from $\sum_iK_i^\dagger K_i=\id_S$. 
With $H_{SA}= H_S + H_A$, we can verify that
\begin{align}
    [H_{SA},V] &= \sum_i \left(\underbrace{[H_S,K_i]}_{= \omega_i K_i} \otimes \ketbra{i}{i_0} +  K_i \otimes \underbrace{[H_A,\ketbra{i}{i_0}]}_{= - \omega_i \ketbra{i}{i_0}}\right) \notag \\
    &=0,
\end{align}
such that $V$ is an energy-conserving partial isometry satisfying $\Phi(\cdot ) = \tr_A V(\cdot \otimes \eta^*_A)V^\dagger$. As is shown in Ref.~\cite{Faist2021ThermodynamicImplementations} and confirmed for our specific statement in \propref{prop:energy_conserving_unitary_extension} of the Supplemental Material, such an energy conserving isometry $V$ can always be completed to an energy conserving unitary $U$ such that $[U,H_{SA}]=0$ and
\begin{align}
    U \ket{\psi}_S \otimes \ket{i_0}_A  = V \ket{\psi}_S \otimes \ket{i_0}_A,
\end{align}
for all states $\ket{\psi} \in \H_S$. Consequently, there exists an energy conserving unitary $U$ such that
\begin{align}
    \Phi(\cdot)
    =
    \tr _A
    [U(\cdot\otimes\eta_A^*)U^\dagger], \qquad [U, H_{SA}]=0,
\end{align}
and hence we have demonstrated that $\eta_A^* = \ketbra{i_0}_A$, which satisfies $[\eta_A^*, H_A]=0$, is a feasible resource for the optimization problem in \eqref{eq:work_alpha} for any fixed choice of $\alpha \in [0,\infty]$.
The probability of the Gibbs state $\tau_A^\beta$ occupying the energy-eigenlevel $\ket{i_0}$ is
$q_{i_0} = \bra{i_0}\tau_A^\beta \ket{i_0} = Z_\Phi^{-1}$. Since $\eta_A^* = \ketbra{i_0}$, we have $p_{i_0}^* = 1$. Direct substitution into the definition of the
$\alpha$-Rényi divergences in \eqref{eq:alpha_renyi_divergences} yields
\begin{align}
    D_\alpha(\eta_A^*\Vert\tau_A^\beta)= \ln q_{i_0}^{-1}
    =\ln Z_\Phi,
    \qquad\alpha\in[0,\infty].
\end{align}
This establishes $\Delta \F_\alpha (\Phi) \le \beta^{-1}\ln Z_\Phi$, for all $\alpha \in [0,\infty]$.

\emph{Lower bound.}
Let us consider any exact implementation of $\Phi$, which without loss of generality can be written
\begin{align}
    \Phi(\rho)
    &=
    \tr _E
    [U(\rho\otimes\sigma_E)U^\dagger],
    &
    [U,H_S+H_E]&=0,
\end{align}
where $ \sigma_E=\eta_A\otimes\tau_B^\beta$ is the state of the composite system  $E = AB$ consisting of the ancillary resource system $A$ plus thermal bath system $B$, with thermal state $\tau_E^\beta=\tau_A^\beta\otimes\tau_B^\beta$. Since $[\sigma_E,H_E]=0$, there exists a common eigenbasis $\{\ket{\ell}\}_\ell$ of
$\sigma_E$ and $H_E$ in which we can decompose $\sigma_E$ as
\begin{align}
    \sigma_E
    =
    \sum_{\ell\in L}p_\ell|\ell\rangle\langle\ell|,
    \quad
    p_\ell>0,
    \quad
    H_E|\ell\rangle=E_\ell|\ell\rangle,
\end{align}
where $L$ indexes the support of $\sigma_E$. Let $\{\ket{r}_E\}_r$ be an energy eigenbasis of $H_E$ and define the operators:
\begin{align}
    L_{r,\ell}
    \coloneqq
    (\id_S\otimes\bra{r}_E)U(\id_S\otimes\ket{\ell}_E).
\end{align}
Then $\{\sqrt{p_\ell}L_{r,\ell}\}_{r,\ell\in L}$ forms  a Kraus representation of $\Phi$.
For an operator $M \in \mathcal B (\H) $, define its vectorized version $ |M\rangle\!\rangle \in \H \otimes \H$ as $|M\rangle\!\rangle
    \coloneqq M \otimes \id \ket{\Omega}$, where $\ket{\Omega} \coloneqq \sum_i \ket{i} \otimes \ket{i}$.
Then equality of the two channel representations implies that
\begin{align}
    \sum_i|K_i\rangle\!\rangle\langle\!\langle K_i|
    =
    \sum_{\ell\in L,r}
    p_\ell|L_{r,\ell}\rangle\!\rangle
           \langle\!\langle L_{r,\ell}|.
    \label{eq:renyi_exact_choi}
\end{align}
If a vector $\ket{v}\in \H_S \otimes \H_S $ is orthogonal to all vectors in the set
$\{|K_i\rangle\!\rangle\}_i$, its expectation value with respect to the
left hand side of \eqref{eq:renyi_exact_choi} vanishes. Every term on the right hand side of \eqref{eq:renyi_exact_choi}
is non-negative, and $p_\ell>0$, so $\ket{v}$ must also be
orthogonal to every $|L_{r,\ell}\rangle\!\rangle$.
Thus, each $L_{r,\ell}$ lies in the linear span of the set $\{K_i\}_i$. Therefore, we can uniquely write, for every $\ell \in L$:
\begin{align}
    L_{r,\ell}=\sum_i c_{ri\ell}K_i, \qquad c_{ri\ell} \in \mathbb{C}.
\end{align}
Hence, we have
\begin{align}
    U \ket{\psi}_S \otimes \ket{\ell}_E &= \sum_r (\id_S \otimes \ketbra{r}_E)( U \ket{\psi}_S \otimes \ket{\ell}_E )\notag \\
    &= \sum_r ( L_{r\ell} \ket{\psi}_S) \otimes \ket{r}_E \notag \\
    &= \sum_i K_i \ket{\psi}_S \otimes \sum_r c_{ri\ell} \ket{r}_E.
\end{align}
Defining $\ket{v_{i \ell}}_E \coloneqq\sum_r c_{ri\ell} \ket{r}_E $ we thus have 
\begin{align}\label{subeq:U_K_i_vs}
     U \ket{\psi}_S \otimes \ket{\ell}_E = \sum_i  K_i \ket{\psi}_S \otimes \ket{v_{i\ell}}_E.
\end{align}
Unitarity of $U$ gives, for all $\ell,k\in L$,
\begin{align}
    \sum_{i,j}
    \langle v_{i\ell}|v_{jk}\rangle K_i^\dagger K_j
    =
    \delta_{\ell k}\id_S
    =
    \sum_{i,j}\delta_{\ell k}\delta_{ij}K_i^\dagger K_j.
\end{align}
Rearranging then yields 
\begin{align}
    \sum_{i,j}
    (\langle v_{i\ell}|v_{jk}\rangle -\delta_{\ell k}\delta_{ij}) K_i^\dagger K_j=0.
\end{align}
By assumption, the set of operators $ \{K_i^\dagger K_j\}_{i,j}$ are linearly independent, and hence we can conclude that $\{\ket{v_{i\ell}}\}_{i,\ell}$ form an orthonormal set of  vectors in $\H_E$:
\begin{align}
    \langle v_{i\ell}|v_{jk}\rangle
    =\delta_{\ell k}\delta_{ij}.
    \label{eq:renyi_exact_orthogonality}
\end{align}

Now, using \eqref{subeq:U_K_i_vs} combined with the fact that $[U, H_{SE}]=0$ and
 $[H_S,K_i]=\omega_iK_i$, we obtain for every $\ket{\psi} \in \H_S$:
\begin{align}
    \sum_iK_i\ket{\psi}_S\otimes
    (H_E-E_\ell+\omega_i)\ket{v_{i\ell}}_E
    =0.
\end{align}
Since the set of Kraus operators $\{K_i\}_i$ must themselves be linearly independent (which follows from linear independence of the $\{K_i^\dagger K_j\}_{i,j}$), this implies that $H_E\ket{v_{i\ell}}_E
    =(E_\ell-\omega_i)\ket{v_{i\ell}}_E$.
Writing $Z_E^\beta=\tr e^{-\beta H_E}$, we thus obtain
\begin{align}
    \langle v_{i\ell}|\tau_E^\beta|v_{i\ell}\rangle
    =
    e^{\beta\omega_i}\frac{e^{-\beta E_\ell}}{Z_E^\beta}.
\end{align}
The set $\{\ket{v_{i\ell}} \}_{i,\ell}$ form an orthonormal set by
\eqref{eq:renyi_exact_orthogonality}, so defining the projector onto the support of $\sigma_E$, 
$P_\sigma \coloneqq\sum_{\ell\in L}|\ell\rangle\langle\ell|$, we have
\begin{align}
    1
    \ge
    \sum_{i,\ell\in L}
    \langle v_{i\ell}|\tau_E^\beta|v_{i\ell}\rangle= Z_\Phi\tr (\tau_E^\beta P_\sigma).
    \label{eq:renyi_exact_support}
\end{align}

We now translate this inequality into a bound on the $\alpha$-Rényi divergence between $\sigma_E$ and $\tau^\beta_E$. To this end, note that for any commuting states
$\rho,\tau$, let $P_\rho$ denote the projector onto the support of $\rho$, set $s\coloneqq \tr (\tau P_\rho)$,
and re-normalize the restriction of $\tau$ to this support:
\begin{align}
    \tau_P=\frac{P_\rho\tau P_\rho}{s}.
\end{align}
Direct substitution into the definition of the $\alpha$-Rényi divergences gives for every $\alpha \in [0,\infty]$:
\begin{align}
    D_\alpha(\rho\Vert\tau)
    =
    -\ln s+D_\alpha(\rho\Vert\tau_P)
    \ge-\ln s,
    \label{eq:renyi_support_bound}
\end{align}
where the inequality follows from the non-negativity of the $\alpha$-Rényi divergence between normalized states.

Applying \eqref{eq:renyi_support_bound} and
\eqref{eq:renyi_exact_support}, and noting that adjoining a thermal state does not change
any of these divergences, yields
\begin{align}
  \beta^{-1} D_\alpha(\eta_A\Vert\tau_A^\beta) =  \beta^{-1} D_\alpha(\sigma_E\Vert\tau_E^\beta)
    \ge \beta^{-1} \ln Z_\Phi.
\end{align}
Thus every exact implementation has resource cost
at least $\beta^{-1}\ln Z_\Phi$. Taking the infimum yields $\Delta \F_\alpha(\Phi) \ge \beta^{-1} \ln Z_\Phi$, for all $\alpha \in [0,\infty]$. \end{proof}

%============================================================ End of End Matter ============================================================

\newpage
% ============================================================
% SUPPLEMENTAL MATERIAL
% ============================================================

\clearpage

% Switch to one column (REVTeX or standard LaTeX).
\ifdefined\onecolumngrid
  \onecolumngrid
\else
  \onecolumn
\fi

% Restart section and equation numbering.
\setcounter{section}{0}
\setcounter{subsection}{0}
\setcounter{equation}{0}

\renewcommand{\thesection}{\Roman{section}}
\renewcommand{\thesubsection}{\Alph{subsection}}
\renewcommand{\theequation}{S.\arabic{equation}}

% Optional: give supplemental figures and tables separate numbering.
\setcounter{figure}{0}
\setcounter{table}{0}
\renewcommand{\thefigure}{S.\arabic{figure}}
\renewcommand{\thetable}{S.\arabic{table}}

% Avoid duplicate hyperlink destinations if hyperref is loaded.
\ifdefined\theHsection
  \renewcommand{\theHsection}{supp.\arabic{section}}
  \renewcommand{\theHsubsection}{supp.\arabic{section}.\arabic{subsection}}
\fi
\ifdefined\theHequation
  \renewcommand{\theHequation}{supp.\arabic{equation}}
\fi
\ifdefined\theHfigure
  \renewcommand{\theHfigure}{supp.\arabic{figure}}
\fi
\ifdefined\theHtable
  \renewcommand{\theHtable}{supp.\arabic{table}}
\fi

\begin{center}
  \large\bfseries Supplemental Material
\end{center}

% Include sections and subsections in the contents.
%\setcounter{tocdepth}{0}

\tableofcontents
\bigskip

\section{Preliminaries}

To begin, let us establish some convenient notation that we shall use throughout this supplemental material.
We recall that throughout whenever we consider some physical quantum system $S$, we assume that $S$ is finite dimensional and comes equipped with a Hamiltonian $H_S \coloneqq \sum_k E_k \ketbra{k}_S$, where each $\ket{k}_S$ is an energy eigenvector with associated eigenenergy $E_k$ in the spectrum of $H_S$, which we denote by $\mathrm{spec}(H_S)$.
We assume that the state of thermal equilibrium of the system $S$ at inverse temperature $\beta= (kT)^{-1}$, where $k$ is the Boltzmann constant and $T$ is the temperature, is given by the thermal Gibbs state $\tau^\beta_S\coloneqq e^{-\beta H_S} / \tr(e^{-\beta H_S})$. Furthermore, throughout this work we assume that this fixed inverse temperature takes a finite value in the range: $ 0 < \beta < \infty$.

For a linear operator $X$, the \textit{trace norm}, \textit{Hilbert-Schmidt norm,} and \textit{operator norm} of $X$, respectively can be defined as:
\begin{align}
\lVert X\rVert_1
    \coloneqq
    \operatorname{tr}\sqrt{X^\dagger X}, \qquad    \lVert X\rVert_2
    \coloneqq
    \sqrt{\operatorname{tr}(X^\dagger X)}, \qquad
    \lVert X\rVert_\infty
    \coloneqq
    \sup_{\langle\psi|\psi\rangle=1}
    \sqrt{\langle\psi|X^\dagger X|\psi\rangle}.
\end{align}
The Hilbert-Schmidt inner product of any two matrices $A$ and $B$ on Hilbert space $\H$ is 
$\langle A,B\rangle\coloneqq \operatorname{tr}(A^\dagger B)$.
We shall also make use of the duality between the trace and operator norms~\cite[Eq.~(1.173)]{Watrous2018TQI}:
\begin{align}
    \lVert X\rVert_1
    =
    \max_{\lVert Y\rVert_\infty\le1}
    \left|\operatorname{tr}(Y^\dagger X)\right|.
\end{align}

Fix an orthonormal basis $\{\ket{j}_S\}_{j=1}^d$ for $S$ and another $\{\ket{j}_{\tilde{S}}\}_{j=1}^d$ for a reference system $\tilde{S}$ that is isomorphic to $S$. Then for any linear operator $X$ on $S$, we can define its vectorization $|X\rangle\!\rangle \in \H_S \otimes \H_{\tilde{S}}$ as
\begin{align}
    |X\rangle\!\rangle
    \coloneqq
    (X_S\otimes \id_{\tilde{S}})|\Omega_d\rangle,
    \qquad
    \ket{\Omega_d}
    \coloneqq
    \sum_{j=1}^d\ket{j}_S\otimes\ket{j}_{\tilde{S}} = | \id \rangle\!\rangle.
\end{align}
Notice that vectorization
preserves the Hilbert-Schmidt inner product $ \langle\!\langle A|B\rangle\!\rangle
    =
    \operatorname{tr}(A^\dagger B)$ and satisfies the following useful ricochet property:
\begin{align} \label{eq:ricochet_vectorization}
    A \otimes B^T \, | X \rangle\!\rangle  = | A X B \rangle\!\rangle 
\end{align}

With this convention, the  \textit{Choi matrix} $ J_\Phi
    \coloneqq
    (\Phi\otimes\operatorname{id}_{\tilde S})(|\Omega_d\rangle\langle\Omega_d|)$
of the channel $\Phi_{S\to S}$, with Kraus representation
$\Phi(X)=\sum_i K_i X K_i^\dagger$, can be written
\begin{align}
    J_\Phi=\sum_i|K_i\rangle\!\rangle
                   \langle\!\langle K_i|.
\end{align}

\subsection{Representations of covariant channels}

We will make repeated use of two different convenient representations of time-covariant channels, so it is worth spending some time outlining them here. First, we recall from the main text that a channel  $\E_{S \rightarrow S'} $ is called \textit{time-translation covariant} with respect to the generating Hamiltonians $H_S$ and $H_{S'}$ on the input and output spaces, $\H_S$ and $\H_{S'}$, respectively, or here simply just \textit{covariant}, whenever
\begin{align} 
    \E\left(e^{-iH_{S} t}(\cdot) e^{iH_{S} t}\right)= e^{-iH_{S'} t} \E(\cdot) e^{iH_{S'} t},
\end{align}
for all times $t \in \mathbb{R}$. Moreover, for a Hamiltonian $H_S$ let us define its \textit{Bohr spectrum} according to~\cite{Lostaglio2019Review}
\begin{align}
    \bm{\Omega}(H_S) \coloneqq \{ \omega = E_i -E_j \ | \ E_i, E_j \in \mathrm{spec}(H_S) \} ,
\end{align}
which corresponds to the set of all transition frequencies between the energy eigenvalues in the spectrum $\mathrm{spec}(H_S)$ of the Hamiltonian $H_S$. The following proposition provides a useful characterization of Kraus representations of time-translation covariant channels, which will be essential to our proof strategy, and follows as a consequence of the Kraus representation given in Proposition~4 of Ref.~\cite{Marvian2016quantifycoherence}.

\begin{proposition}[Kraus representations of time-translation covariant channels~\cite{Marvian2016quantifycoherence}] \label{prop:time-cov_commutator} Let $S$ be a finite-dimensional quantum system with Hamiltonian $H_S$. Any time-translation covariant channel $\Phi_{S \rightarrow S}$ admits a Kraus representation $\Phi(\cdot)
    =\sum_a K_a(\cdot) K_a^\dagger$ such that each Kraus operator satisfies:
\begin{align}
    [H_S,K_a]&=\omega_aK_a,
\end{align}
for some collection of real-valued coefficients $\omega_a \in \bm{\Omega}(H_S)$ drawn from the Bohr spectrum of $H_S$, and where the number of Kraus operators at each distinct $\omega \in \bm{\Omega}(H_S)$ is at most
\begin{align}
    m_\omega
    \coloneqq
    \#\{(i,j):E_i-E_j=\omega\}.
\end{align}
\end{proposition}
\begin{proof} Let $J_\Phi$ be the Choi matrix of $\Phi$.
The fact that $\Phi$ is time-translation covariant implies that $[J_\Phi,G]=0$ (e.g. see \cite{Lostaglio2019Review,Marvian2012Phd}), where $G:=H_S\otimes \id-\id \otimes H_S^{T}$, which has eigenvalues in the Bohr spectrum $\bm{\Omega}(H_S)$ of $H_S$. The fact that $J_\Phi $ and $G$ are also both Hermitian and  $[J_\Phi,G]=0$ means that they admit a common orthonormal eigenbasis. Decompose $J_\Phi$ in this basis as
\begin{align}
    J_\Phi=\sum_{a : \lambda_a >0}\lambda_a\ketbra{v_a},
    \qquad
    G|v_a\rangle=\omega_a|v_a\rangle, \qquad \omega_a \in \bm{\Omega}(H_S). \label{subeq:G_eigs}
\end{align}
Define $|K_a\rangle\!\rangle\coloneqq \sqrt{\lambda_a}|v_a\rangle$ so that $J_\Phi = \sum_a |K_a \rangle \! \rangle \langle \! \langle K_a |$.
The operators $\{K_a\}_a$ therefore form a Kraus
representation of $\Phi$, such that
$\Phi(\cdot)=\sum_a K_a(\cdot)K_a^\dagger$. Meanwhile, direct calculation gives
\begin{align}
    |[H_S,K_a]\rangle\!\rangle= \left( H_S K_a \otimes \id - \id \otimes (K_a H_S)^T \right) |\id\rangle\!\rangle
    =G|K_a\rangle\!\rangle
    =\omega_a|K_a\rangle\!\rangle,
\end{align}
where the first two equalities use the ricochet identity in~\eqref{eq:ricochet_vectorization}, and the final equality uses \eqref{subeq:G_eigs}. This establishes that $[H_S,K_a]=\omega_a K_a$ for every Kraus operator in the set $\{K_a\}_a$.

Finally, each vector $\ket{v_a}$ with $\omega_a=\omega$ lies in the eigenspace $\ker(G-\omega\id)$, and these vectors are orthonormal, so their number cannot exceed the dimension of this eigenspace. Choosing the vectorization basis to be the energy eigenbasis, $G(\ket{i}\otimes\ket{j})=(E_i-E_j)\ket{i}\otimes\ket{j}$, and hence
\begin{align}
    \#\{a:\omega_a=\omega\}
    \le\dim\ker(G-\omega\id)
    =\#\{(i,j):E_i-E_j=\omega\}
    =m_\omega,
\end{align}
where pairs of basis labels are counted with multiplicity. This completes the proof. \end{proof}

For constructing upper bounds on the work cost of implementing time-covariant channels we shall make use of a similar proof strategy presented in Ref.~\cite{Faist2021ThermodynamicImplementations}, which is based on the existence of a covariant Stinespring dilation for any time-covariant channel.

\begin{proposition}[Covariant Stinespring dilation~\cite{Scutaro1979CovDilation,Marvian2012Phd,Faist2021ThermodynamicImplementations}]
Let $S$ be a quantum system with Hamiltonian $H_S$ and let $\E_{S \rightarrow S}$ be covariant with respect to time-translations generated by $H_S$. 
Then, there exists an ancillary system $A$ with Hamiltonian $H_A$ which has an eigenstate $\ket{0}_A$ corresponding to eigenenergy zero, and an energy conserving unitary $U_{SA}$ such that
    \begin{align}
        \E(\cdot) = \tr_A U \left( (\cdot) \otimes \ketbra{0}_A \right) U^\dagger ; \qquad [U, H_S + H_A]=0.
    \end{align}
\end{proposition}

Finally, we will need the following technical result, which is a variation of~\cite[Proposition~C1-C2]{Faist2021ThermodynamicImplementations}. For the sake of completeness, here we shall prove the particular statement we shall make use of.
\begin{proposition}[\cite{Faist2021ThermodynamicImplementations}]
\label{prop:energy_conserving_unitary_extension}
Let $S$ and $A$ be two quantum systems equipped with Hamiltonians $H_S$ and $H_A$ such that $H_A \ket{0}_A =0$ for some energy eigenstate $\ket{0}_A \in \H_A$. Suppose there exists a linear operator $V_{SA}$ such that $V_{SA}^\dagger V_{SA} = \id_S \otimes \ketbra{0}_A$  and $[V_{SA},H_{SA}]=0$ where $H_{SA} = H_S + H_A$. Then $V_{SA}$ can always be extended to an energy conserving unitary $U_{SA}$ such that for all $\ket{\psi}_S \in \H_S$
\begin{align}
    U_{SA} \ket{\psi}_S \otimes \ket{0}_A = V_{SA} \ket{\psi}_S \otimes \ket{0}_A.
\end{align}
    
\end{proposition}
\begin{proof}
Let $\Pi^{(E)}$ be the spectral projector of $H_{SA}$
corresponding to total energy eigenvalue $E$, such that $H_{SA} = \sum_E E\Pi^{(E)}$. 
Let us write the subspaces $ \mathcal H^{(E)}\coloneqq \operatorname{Im}\Pi^{(E)}$ of the total Hilbert space $\H_{SA}$ associated with each energy eigenvalue $E$ in the spectrum of $H_{SA}$, such that the total Hilbert space $\H_{SA}$ can be decomposed as $\H_{SA} = \bigoplus_E \H^{(E)}$. Define the projector $ P_{\mathcal K}
=\id_S\otimes\ketbra{0}_A$ onto the input subspace $\mathcal K$ of $\H_{SA}$ on which the partial isometry  $V_{SA}$ acts.  
Since $|0\rangle_A$ is an energy eigenstate we have
$[P_{\mathcal K},H_{SA}]=0$, and hence we can decompose $\K$ according to
\begin{align}
    \mathcal K=\bigoplus_{E \in \mathrm{spec}(H_{SA})}\mathcal K^{(E)},
    \qquad
    \mathcal K^{(E)}\coloneqq \mathcal K\cap\mathcal \H^{(E)}.
\end{align}
Now, for each $E$, let us fix an orthonormal basis
$\{|u^{(E)}_j\rangle\}_{j=1}^{k_E}$ of $\mathcal K^{(E)}$, where $k_E \coloneqq \mathrm{dim}(\K^{(E)})$.
Since $V_{SA}^\dagger V_{SA}=P_{\mathcal K}$ and
$[V_{SA},H_{SA}]=0$, the vectors
\begin{align}
|v^{(E)}_j\rangle=V_{SA}|u^{(E)}_j\rangle,
    \qquad 1\le j\le k_E,
\end{align}
are mutually orthonormal and belong to $\mathcal H^{(E)}$. As is done in the proof of Lemma~7.2 of Ref.~\cite{Faist2021ThermodynamicImplementations}, we can always complete both sets to orthonormal bases of the energy eigenspace,
indexed by $1\le k \le h_E$, where $h_E \coloneqq \mathrm{dim}(\H^{(E)})$,
and define
\begin{align}
    U=\sum_{E\in \mathrm{spec}(H_{SA})}\sum_{k=1}^{h_E}
      |v^{(E)}_k\rangle\langle u^{(E)}_k|.
\end{align}
This operator is unitary because it maps an orthonormal
basis of $SA$ to another. It commutes with $H_{SA}$
because each basis vector is mapped within the same
energy eigenspace. Finally, it agrees with $V_{SA}$ on
$\mathcal K$, since it agrees on every basis vector
$|u^{(E)}_k\rangle$ with $k\le k_E$. Therefore,
\begin{align}
U(|\psi\rangle_S\otimes|0\rangle_A)
    =V(|\psi\rangle_S\otimes|0\rangle_A),
\end{align}
as required.

\end{proof}

\subsection{Upper bounds on the work cost of covariant channels}
\label{appx:upper_time_covariant}

Here we shall leverage the two channel representations for time-translation covariant channels presented in the previous section (Propositions~\ref{prop:time-cov_commutator} and~\ref{prop:energy_conserving_unitary_extension}) to establish Eq.~\eqref{eq:upper_bound_work_cov} of the main text. While, to our knowledge, this uniform upper bound on the up-front one-shot work cost of covariant channels has not appeared previously in the literature, the proof method is not new and is rather based on the strategies provided in Refs.~\cite{Faist2021ThermodynamicImplementations,Chen2026TTR}.

\begin{proposition} \label{prop:bound_time_covariant}
Let $S$ have dimension $d$ and Hamiltonian $H_S$, with maximum energy
level difference $\Delta_H\coloneqq E_{\max}-E_{\min}$, and let $0<\beta<\infty$.
Every time-translation covariant
channel $\Phi_{S\to S}$ satisfies
\begin{align} 
     W(\Phi)
    \le 2\beta^{-1}\ln d+ \Delta_H.
\end{align}
\end{proposition}
\begin{proof}
We construct an exact implementation of a generic time-translation covariant map using an
energy-conserving unitary and a pure ancillary resource state. Bounding the formation cost of this ancillary state then proves the claim.

To begin, fix $H_S=\sum_{i=0}^{d-1} E_i\ketbra{i}$.
Since $\Phi$ is time-translation covariant, by \propref{prop:time-cov_commutator} it admits a Kraus representation
\begin{align}
    \Phi(\rho)
    =\sum_a K_a\rho K_a^\dagger,
    \qquad
    [H_S,K_a]&=\omega_aK_a, \qquad \omega_a \in \bm{\Omega}(H_S),
    \label{eq:upper_definite_shifts}
\end{align}
where the number of Kraus operators required
for a given shift $\omega \in \bm{\Omega}(H_S)$ can be chosen to be at most
\begin{align}
    m_\omega
    \coloneqq
    \#\{(i,j):E_i-E_j=\omega\}.
    \label{eq:upper_shift_multiplicity}
\end{align}

Now, we shall introduce an ancillary system $A$ with a sufficient energy spectrum to compensate for these possible energy shifts.
In particular, let $A$ have the following $d^2$ orthonormal basis states
$\{|i,j\rangle_A\}_{i,j=0}^{d-1}$ and Hamiltonian
\begin{align}
    H_A
    =\sum_{i,j=0}^{d-1}
       (E_j-E_i)|i,j\rangle\langle i,j|_A.
    \label{eq:upper_ancilla_H}
\end{align}
For each shift $\omega$, this ancilla has exactly
$m_\omega$ basis states of energy $-\omega$.
By \eqref{eq:upper_shift_multiplicity}, we can therefore
assign every Kraus operator $K_a$ a distinct basis
state $|a\rangle_A$ satisfying
\begin{align} \label{subeq:H_a_0mega_a}
    H_A|a\rangle_A=-\omega_a|a\rangle_A.
\end{align}
Choose the initial state of the ancilla to be $\ket{0}_A \coloneqq \ket{0,0}_A$, such that $H_A \ket{0}_A = 0$.
On the input subspace
$\mathcal H_S\otimes\operatorname{span}\{|0\rangle_A\}$,
define the map
\begin{align}
    V_{SA}\coloneqq \sum_a K_a \otimes \ketbra{a}{0}_A.
    \label{eq:upper_isometry}
\end{align}
We can readily verify that $V_{SA}^\dagger V_{SA} =\id_S \otimes \ketbra{0}_A $. Moreover, by construction, we have $[V_{SA},H_{SA}]=0$, which follows from Eqs.~\eqref{eq:upper_definite_shifts} and \eqref{subeq:H_a_0mega_a}.
Thus, by \propref{prop:energy_conserving_unitary_extension}, we can complete $V_{SA}$ to an energy conserving unitary $U_{SA}$ satisfying $[U_{SA},H_{SA}]=0$ and
\begin{align}
    V_{SA} \ket{\psi}_S \otimes \ket{0}_A = U_{SA}\ket{\psi}_S \otimes \ket{0}_A ,
\end{align}
for all states $\ket{\psi}_S \in \H_S$, such that
\begin{align}
    \tr _A
    \left[
      U(\rho\otimes\ketbra{0}_A)U^\dagger
    \right]
    &=\sum_aK_a\rho K_a^\dagger
    =\Phi(\rho).
\end{align}
Thus, the ancillary state $|0\rangle_A$ is a sufficient resource for exact simulation by thermal operations.
Using the work-of-formation formula
\cite{Horodecki2013FundamentalLimitations},
and noting that $|0\rangle_A$ has zero energy, we obtain
\begin{align}
    W(\Phi)
    &\le \beta^{-1} D_{\max}(\ketbra{0}_A\Vert\tau_A^\beta)= \beta^{-1} \ln\sum_{i,j}e^{\beta(E_i-E_j)} \notag\\
    &\le\beta^{-1}\ln \left(d^2e^{\beta\Delta_H}\right)
    =2\beta^{-1}\ln d+\Delta_H,
\end{align}
as claimed.
\end{proof}

\subsection{The exact work of formation}

Let us recall from \eqref{eq:approx_wof} of the main text our definition of the \textit{exact work of formation}~\cite{Horodecki2013FundamentalLimitations} of the quasi-classical athermality resource state $\eta_A$:
\begin{align} \label{eq:wof_appx}
    W_{\rm form}(\eta) \coloneqq \lim_{\delta \rightarrow 0} W_{\rm form}^\delta(\eta) = \beta^{-1} D_{\max} (\eta|| \tau^\beta),
\end{align}
where $D_{\max} (\eta || \tau^\beta) \coloneqq \ln \min \{\lambda \, | \, \eta \le \lambda \tau^\beta \}$ is the \textit{max-relative entropy}~\cite{Datta2009MinRelEntropy} between the states $\eta$ and $\tau^\beta$. In our proofs, we shall make use of the following operator inequalities, which follow straightforwardly from this definition in \eqref{eq:wof_appx}.

\begin{lemma}
\label{lem:resource_domination_explicit}

Let $A$ and $B$ be two quantum systems with Hamiltonians $H_A$ and $H_B$. Moreover, let $w \coloneqq  W_{\rm form}(\eta_A)$ for some state $\eta_A$ of $A$. Then $ \eta_A\le e^{\beta w}\tau_A^\beta$. 
Consequently, for the composite system
$E=AB$ with Hamiltonian $H_E=H_A+H_B$, and Gibbs state $\tau_E^\beta
    =\tau_A^\beta\otimes\tau_B^\beta$, we have:
\begin{align}
    \sigma_E
    &\coloneqq\eta_A\otimes\tau_B^\beta
      \le e^{\beta w}\tau_E^\beta.
    \label{eq:resource_domination_explicit}
\end{align}
\end{lemma}
\begin{proof} The first operator inequality follows immediately from the definition of $w=W_{\rm form}(\eta)$. In particular, letting $\lambda^*=\min \{\lambda \, | \, \eta \le \lambda \tau^\beta \}$, we have $\eta \le \lambda^* \tau^\beta $ and $w = \beta^{-1} \ln \lambda^*$. The second operator inequality follows from the fact that $X_A \ge 0$ and $Y_B \ge 0$ implies that $X_A \otimes Y_B \ge 0$ (with $X_A \coloneqq e^{\beta w } \tau_A^\beta - \eta_A \ge 0$ and $Y_B \coloneqq \tau_B^\beta \ge 0$). \end{proof}

\subsection{Maximal athermality content of a system}
\begin{proposition}
\label{prop:max_athermality}
Let $S$ be a system of dimension $d\ge2$ with Hamiltonian $H_S$ and Gibbs state
$\tau\coloneqq\tau_S^\beta$, and let $\ket{E_{\max}}$ be an eigenvector of $H_S$
with the largest eigenvalue $E_{\max}$. Then, for every $\alpha$-Rényi divergence $D_\alpha$, for $\alpha \in [0, \infty]$, we have
\begin{align}
    \mathcal A(S)
\coloneqq\beta^{-1}\max_{\rho_S}D_\alpha(\rho_S\Vert\tau_S^\beta)
    =E_{\max}+\beta^{-1}\ln Z_S ,
\end{align}
with the maximum attained by $\ketbra{E_{\max}}$.
\end{proposition}

\begin{proof}

Let us define the minimum eigenvalue of the Gibbs state $\tau_{\min}\coloneqq\bra{E_{\max}}\tau_S^\beta\ket{E_{\max}}
=e^{-\beta E_{\max}}/Z_S$, $P\coloneqq\ketbra{E_{\max}}$, and fix an arbitrary state $\rho$ of $S$. Since
$d\ge2$, we have $\tau_{\min}<1$, so we can define
\begin{align}
    \sigma\coloneqq\frac{\tau-\tau_{\min}\rho}{1-\tau_{\min}} .
\end{align}
$\sigma$ is a valid state since it has unit trace and $\sigma\ge0$ because
$\tau\ge\tau_{\min}\id\ge\tau_{\min}\rho$. Consider the measure-and-prepare
channel
\begin{align}
    \mathcal N(X)\coloneqq\tr(PX)\,\rho+\tr[(\id-P)X]\,\sigma .
\end{align}
The channel $\mathcal N$ is Gibbs-preserving, since $\tr(P\tau)=\tau_{\min}$ gives
\begin{align}
    \mathcal N(\tau)=\tau_{\min}\rho+(1-\tau_{\min})\,\sigma=\tau ,
\end{align}
and it satisfies $\mathcal N(P)=\rho$. By the data-processing inequality,
\begin{align}
    D_\alpha(\rho\Vert\tau)
    =D_\alpha\bigl(\mathcal N(P)\Vert\mathcal N(\tau)\bigr)
    \le D_\alpha(P\Vert\tau) .
\end{align}
Since $P$ commutes with $\tau$ and is an eigenprojector of $\tau$ with
eigenvalue $\tau_{\min}$, every quantum R\'enyi divergence reduces to its
classical value on this pair, namely
$D_\alpha(P\Vert\tau)=-\ln\tau_{\min}$ for all $\alpha$. Hence
$D_\alpha(\rho\Vert\tau)\le-\ln\tau_{\min}$ for every $\rho$, with equality at
$\rho=P$. Finally,
$-\ln\tau_{\min}=\beta E_{\max}+\ln Z_S$.
\end{proof}

\section{Time-covariant extreme channels}

We recall from the main text that the set of quantum channels is convex and compact, and hence has extreme points, which we shall here call \textit{extreme channels}. In particular, extreme channels are those which cannot be written as a (non-trivial) convex combination with any other channel.
A channel $\E$ with linearly independent Kraus operators $\{K_i\}_i$ is extreme if and only if the set of operators $\{K_i^\dagger K_j\}_{i,j}$ is linearly independent~\cite{Choi1975,Landau1993Birkhoff}, namely,
\begin{align} 
    \sum_{i,j} c_{ij }K_i^\dagger K_j=0 \quad \implies \quad c_{ij}= 0, \forall i,j.
\end{align}

The proof of our main result leverages a class of channels which are both covariant and extreme in the set of quantum channels. 
We highlight that group-covariant extreme channels have been studied previously in the literature~\cite{Memarzadeh2022ExtremeCov}.

\subsection{Preliminary technical lemmas}

Here we present a series of technical lemmas which will be needed to prove our main result presented in \thmref{thm:qutrit_family_bounds} of the main text.

\begin{lemma}
\label{lem:coefficient_recovery_explicit}
Let $K_1,\ldots,K_m$ be operators such that
$\{K_a^\dagger K_b\}_{a,b=1}^m$ is linearly independent.
Define
\begin{align}
    \kappa
    \coloneqq
    \min_{\sum_{a,b}|c_{ab}|^2=1}
    \left\|\sum_{a,b}c_{ab}K_a^\dagger K_b\right\|_2.
\end{align}
Then $\kappa>0$, and there are matrices $F_{ab}$ satisfying
\begin{align} \label{eq:F_ab_identities}
    \tr (F_{ab}^\dagger K_c^\dagger K_e)
    &=\delta_{ac}\delta_{be},
    &
    \|F_{ab}\|_\infty&\le\kappa^{-1}.
\end{align}
Writing $f_{ab}(\cdot)=\tr [F_{ab}^\dagger( \cdot)]$,
for every auxiliary space and every operator $Y$,
\begin{align}
    \|(f_{ab}\otimes\mathrm{id})(Y)\|_1
    \le\kappa^{-1}\|Y\|_1.
    \label{eq:coefficient_recovery_bound_explicit}
\end{align}
\end{lemma}

\begin{proof}
Consider the following linear map $\L : M_m (\mathbb{C}) \rightarrow \B(\H_S)$ 
\begin{align}
    \mathcal L(C)=\sum_{a,b}C_{ab}K_a^\dagger K_b; \qquad C \coloneqq (C_{ab}).
\end{align}
The assumed linear independence of $\{K_a^\dagger K_b\}_{a,b}$
implies that $\mathcal L(C)=0$ only when every coefficient
$C_{ab}$ vanishes. Thus $\ker\mathcal L=\{0\}$, so
$\mathcal L$ is injective.
 Moreover, we can identify
 \begin{align}
     \kappa = \min_{\norm{C}_2=1} \norm{\L(C)}_2,
 \end{align}
 such that $\kappa>0$ (which follows again from the assumption of linear independence).

For coefficient matrix units $E_{ab}=|a\rangle\langle b|$,
define
\begin{align}
    F_{ab}
    =\mathcal L(\mathcal L^\dagger\mathcal L)^{-1}(E_{ab}),
\end{align}
such that $\mathcal L^\dagger(F_{ab})=E_{ab}$.
Then we have
\begin{align}
\tr(F_{ab}^\dagger K_c^\dagger K_e) =    \tr[F_{ab}^\dagger \L(E_{ce})] = \tr(E_{ab}^\dagger E_{ce}) = \delta_{ac} \delta_{be},
\end{align}

which gives the first identity in \eqref{eq:F_ab_identities}.

Now, writing $\A \coloneqq (\L^\dagger \L)$, using the Cauchy-Schwarz inequality for the Hilbert-Schmidt norm gives
\begin{align}
    \norm{F_{ab}}_2^2 &= \langle \L \A^{-1}(E_{ab}), \L \A^{-1}(E_{ab})\rangle =\langle E_{ab},  \A^{-1}(E_{ab})\rangle  \notag \\
    & \le \norm{E_{ab}}_2  \norm{ \A^{-1}(E_{ab})}_2 = \norm{ \A^{-1}(E_{ab})}_2 \label{subeq:f_normynorm1}
\end{align}

For arbitrary $C \in M_m(\mathbb{C})$, set $D = \A^{-1}(C)$, then
\begin{align}
    \kappa^2 \norm{D}_2^2 \le \norm{\L(D)}_2^2  = \langle D , C\rangle \le \norm{D}_2\norm{C}_2.
\end{align}
Choosing $C = E_{ab}$, such that $D = \A^{-1}(E_{ab})$, and rearranging this gives the inequality:
\begin{align}
    \norm{\A^{-1}(E_{ab})}_2 \le \kappa^{-2}. \label{subeq:f_normynorm2}
\end{align}

Combining \eqref{subeq:f_normynorm1} and \eqref{subeq:f_normynorm2} yields 
\begin{align}
    \|F_{ab}\|_\infty
    \le\|F_{ab}\|_2
    \le\kappa^{-1},
\end{align}
which confirms the inequality in \eqref{eq:F_ab_identities}.

Finally, we have 
\begin{align}
   \norm{\tr [F^\dagger\,(\cdot)
        \otimes\mathrm{id}_A](Y)}_1&= \norm{\tr_S [(F_S^{\dagger} \otimes \id_A)(Y)]}_1 =
    \sup_{\|Z\|_\infty\le1}
    \left|
       \tr [(F^\dagger\otimes Z^\dagger)Y]
    \right|
    \notag\\
    &\le  \sup_{\|Z\|_\infty\le1}\norm{F}_\infty \norm{Z}_\infty \norm{Y}_1 \le\|F\|_\infty\|Y\|_1, \label{subeq:trF_dagger_eqtn}
\end{align}
where the first inequality follows from Hölder's inequality and the second from the definition of the supremum.
Applying \eqref{subeq:trF_dagger_eqtn} to $F_{ab}$ proves
\eqref{eq:coefficient_recovery_bound_explicit}. This completes the proof.\end{proof}

\begin{lemma}
\label{lem:projected_dilation_explicit}
Let $\Phi_S$ be a quantum channel acting on a $d$-dimensional system $S$ with linearly independent Kraus operators $K_a$ satisfying $[H_S,K_a]=\omega_aK_a$. 
Furthermore, suppose that $\|\Psi-\Phi\|_\diamond\le\varepsilon$ where $\Psi_S$ is a channel of the form
\begin{align} \label{eq:implementation_in_lemma}
    \Psi_S(\rho)\coloneqq \tr_E
      [U(\rho_S\otimes\sigma_E)U^\dagger], \qquad
    [U,H_S+H_E]&=0.
\end{align}
Then there are operators $B_a$ on $\H_E$ satisfying $[H_E,B_a]=-\omega_aB_a$ such that, for $V_{SE}\coloneqq \sum_aK_a\otimes B_a$,
\begin{align}
    \left\|
    (\id_S\otimes\sqrt\sigma)(V^\dagger V-\id_{SE})
    (\id_S\otimes\sqrt\sigma)
    \right\|_1
    \le2d\sqrt\varepsilon.
    \label{eq:dilation_defect_explicit}
\end{align}
\end{lemma}

\begin{proof}
To start, let us decompose $\sigma_E$ in its energy eigenbasis $\{\ket{\ell} \}$ as $\sigma_E=\sum_\ell p_\ell\ketbra{\ell}$, 
and expand the unitary $U_{SE}$ as
\begin{align}
U=\sum_{q,\ell}U_{q\ell}\otimes \ketbra{q}{\ell}_E,
\end{align}
where $ U_{q\ell}\coloneqq (\id_S\otimes\langle q|_E)U(\id_S\otimes|\ell\rangle_E).$ Let $\mathcal P$ be the Hilbert--Schmidt orthogonal projection
onto $\mathcal K\coloneqq\operatorname{span}\{K_a\}_{a=1}^m$ and define:
\begin{align}
    V_{SE}
    &\coloneqq(\mathcal P_S\otimes\mathrm{id}_E)(U_{SE})
     =\sum_{q,\ell}\mathcal P(U_{q\ell})
         \otimes\ketbra{q}{\ell}.
\end{align}
Since $\mathcal P(U_{q\ell})\in\mathcal K$, there are coefficients
$b_a^{(q\ell)}$ such that $\mathcal P(U_{q\ell})=\sum_a b_a^{(q\ell)}K_a$. Consequently,
\begin{align}
    V=\sum_aK_a\otimes B_a,
    \qquad
    B_a\coloneqq
\sum_{q,\ell}b_a^{(q\ell)}\ketbra{q}{\ell}.
    \label{eq:projected_V_expansion}
\end{align}
The coefficients, and hence the operators $B_a$, are unique
because the $K_a$ are linearly independent.

Now, the assumption $[H_S,K_a]=\omega_aK_a$ implies that $\forall t \in \mathbb{R}$:
\begin{align}
    \mathcal U_S^t(K_a)=e^{-it\omega_a}K_a,
\end{align}
where $\U_S^t(\cdot) \coloneqq e^{-i H_S t}(\cdot) e^{i H_S t} $. Thus $\mathcal K$ is invariant under every $\mathcal U_S^t$.
These maps are unitary with respect to the Hilbert--Schmidt
inner product, so they also preserve $\mathcal K^\perp$.
Consequently, $\mathcal P\mathcal U_S^t
    =\mathcal U_S^t\mathcal P$, and therefore $V$ is also time-translation invariant, which we can verify according to
\begin{align}
    (\mathcal U_S^t\otimes\mathcal U_E^t)(V)
    &=
    (\mathcal P\otimes\mathrm{id})
    \bigl[(\mathcal U_S^t\otimes\mathcal U_E^t)(U)\bigr]=(\mathcal P\otimes\mathrm{id})(U)
     =V.
\end{align}
Hence $[H_S+H_E,V]=0$. Expanding this commutator using
\eqref{eq:projected_V_expansion} gives
\begin{align}
    0=
    \sum_a[H_S,K_a]\otimes B_a
    +\sum_aK_a\otimes[H_E,B_a]=
    \sum_aK_a\otimes
       \bigl(\omega_aB_a+[H_E,B_a]\bigr).
\end{align}
Linear independence of the $K_a$ forces each environmental
coefficient to vanish, proving
\begin{align}
    [H_E,B_a]=-\omega_aB_a.
\end{align}

Expanding the implementation in \eqref{eq:implementation_in_lemma} in the chosen eigenbasis of $\sigma$ gives
\begin{align}
    \Psi(\rho)
    =\sum_{q,\ell}p_\ell
       U_{q\ell}\rho U_{q\ell}^\dagger.
\end{align}
Thus $\{\sqrt{p_\ell}U_{q\ell}\}_{q,\ell}$ is a Kraus
representation of $\Psi$.

Now define
\begin{align}
    R\coloneqq U - V.
\end{align}
Moreover, let $\Pi$ be the Hilbert-space orthogonal projector onto $\operatorname{span}\{|K_a\rangle\!\rangle\}_a$, such that $ \Pi|A\rangle\!\rangle
    =|\mathcal P(A)\rangle\!\rangle$.
The Choi operators of $\Psi$ and $\Phi$ can be written as
\begin{align}
J_\Psi=\sum_{q,\ell}p_\ell
      |U_{q\ell}\rangle\!\rangle
      \langle\!\langle U_{q\ell}|,
   \qquad J_\Phi=\sum_a|K_a\rangle\!\rangle\langle\!\langle K_a|.
\end{align}
In particular, $(\id-\Pi)J_\Phi=0$. We have
\begin{align}
    R(\id_S\otimes\sqrt\sigma)
    =
    \sum_{q,\ell}\sqrt{p_\ell}\,
       (\mathrm{id}-\mathcal P)(U_{q\ell})
       \otimes\ketbra{q}{\ell}.
\end{align}
Using the orthonormality of the set $\{\ket{\ell}_E\}$, by direct calculation we have
\begin{align}
\|R(\id_S\otimes\sqrt\sigma)\|_2^2=
    \sum_{q,\ell}p_\ell
       \|(\mathrm{id}-\mathcal P)(U_{q\ell})\|_2^2
   =
    \sum_{q,\ell}p_\ell
       \langle\!\langle U_{q\ell}|
       (\id-\Pi)|U_{q\ell}\rangle\!\rangle
    =\tr [(\id-\Pi)J_\Psi]. \label{eq:weighted_remainder_Choi}
\end{align}
Thus this norm measures the Choi weight of the implemented
channel outside the target Kraus span.
Because $(\id-\Pi)J_\Phi=0$, equation
\eqref{eq:weighted_remainder_Choi} implies
\begin{align} \|R(\id_S\otimes\sqrt\sigma)\|_2^2=\tr [(\id-\Pi)(J_\Psi-J_\Phi)]\le\|\id-\Pi\|_\infty\,\|J_\Psi-J_\Phi\|_1\le\|J_\Psi-J_\Phi\|_1.
\end{align}
On the other hand, our assumption that $\Psi$ provides an $\varepsilon$-implementation of $\Phi$ in the diamond-norm, implies that
\begin{align}
    \|J_\Psi-J_\Phi\|_1
    \le d\|\Psi-\Phi\|_\diamond
    \le d\varepsilon.
\end{align}
Hence, we can conclude that
\begin{align}
    \|R(\id_S\otimes\sqrt\sigma)\|_2
    \le\sqrt{d\varepsilon}.
    \label{eq:weighted_remainder_estimate}
\end{align}

For brevity, let us write $T\coloneqq \id_S\otimes\sqrt\sigma_E$.
Since orthogonal projection cannot increase the Hilbert-Schmidt norm, we have
\begin{align}
  \norm{VT}_2^2 \le  \|UT\|_2^2
    =\tr (\id_S \otimes\sigma_E)
    =d. \label{subeq:VT_UT_bound}
\end{align}

Since $U$ is unitary and $U = V + R$, we have
$V^\dagger V - \id_{SE} = V^\dagger V - U^\dagger U = -(U^\dagger R + R^\dagger V)$.
Applying the triangle inequality and
$\|A^\dagger B\|_1\le\|A\|_2\|B\|_2$ then yields
\begin{align}
    \|T(V^\dagger V-\id_{SE})T\|_1
   &= \norm{T(U^\dagger R + R^\dagger V)T}_1\le\|UT\|_2\|RT\|_2+\|RT\|_2\|VT\|_2
      \notag\\
    &\le
      \sqrt d\,\sqrt{d\varepsilon}
      +\sqrt{d\varepsilon}\,\sqrt d=2d\sqrt\varepsilon,
\end{align}
where in the second inequality we make use of  \eqref{eq:weighted_remainder_estimate} and \eqref{subeq:VT_UT_bound}.
This proves the claimed bound.
\end{proof}

\begin{lemma}
\label{lem:thermal_weight_explicit}
Let $A$ and $B$ be finite-dimensional quantum systems.
Let $\Sigma_A,\Theta_A\ge0$ be operators on $\mathcal H_A$,
and let $\tau_B$ be a density operator on $\mathcal H_B$.
Suppose that a linear operator $X:\mathcal H_A\longrightarrow\mathcal H_B$
and a number $t\ge0$ satisfy
\begin{align}
    \Sigma_A\le t\Theta_A,
    \qquad
    \tau_BX=X\Theta_A.
    \label{eq:thermal_weight_assumptions}
\end{align}
Then
\begin{align}
    t\ge
    \tr_A\Sigma_A
    -\|X^\dagger X-\Sigma_A\|_1.
    \label{eq:thermal_weight_explicit}
\end{align}
\end{lemma}

\begin{proof}
The relation $\tau X=X\Theta$ and its adjoint imply
\begin{align}
    X^\dagger X\Theta
    =X^\dagger\tau X
    =\Theta X^\dagger X.
\end{align}
Thus $\Theta$ and $X^\dagger X$ admit a common orthonormal
eigenbasis $\{|j\rangle\}$, with
\begin{align}
\Theta|j\rangle=\theta_j|j\rangle,
    \qquad
    X^\dagger X|j\rangle=s_j|j\rangle,
\end{align}
where each $s_j \ge 0$.
For each $s_j>0$, define $|u_j\rangle\coloneqq X|j\rangle/\sqrt{s_j}$.
These vectors are orthonormal, since
\begin{align}
    \langle u_i|u_j\rangle
    =\frac{\langle i|X^\dagger X|j\rangle}{\sqrt{s_i} \sqrt{s_j}}
    =\delta_{ij}.
\end{align}
Moreover, $\tau X=X\Theta$ gives
$\tau|u_j\rangle=\theta_j|u_j\rangle$.
Consequently, for
$P\coloneqq \sum_{j:s_j>0}|j\rangle\langle j|$,
\begin{align}
    \tr (\Theta P)
    &=\sum_{j:s_j>0}\theta_j
      =\sum_{j:s_j>0}\langle u_j|\tau|u_j\rangle
      \le\tr \tau=1.
\end{align}
Combining this with $\Sigma\le t\Theta$ implies that $\tr(\Sigma P) \le t \tr (\Theta P) \le t$, and using also the fact that $X^\dagger X(\id-P)=0$,
we conclude that
\begin{align}
    \tr \Sigma
    &=\tr (\Sigma P)
      +\tr [\Sigma(\id-P)]\le t
      +\tr [(\Sigma-X^\dagger X)(\id-P)]\notag \\
    &\le t + \abs{
      \tr [(\Sigma-X^\dagger X)(\id-P)]} \le 
     t+\|\Sigma-X^\dagger X\|_1,
\end{align}
where the last step uses
$\abs{\tr (AQ)}\le\|A\|_1\|Q\|_\infty$
and $\|\id-P\|_\infty\le1$.
Rearranging proves the claim.
\end{proof}

\subsection{Single-shot work cost of time-covariant extreme channels}

We are now in a position to prove the following lemma, which provides upper and lower bounds on the approximate single-shot work cost of simulating channels which are both time-covariant and extreme assuming free access to only thermal operations.

\begin{lemma}
\label{lemma:extreme_cov_bounds}
Let $S$ be a $d$-dimensional quantum system with Hamiltonian $H_S$. Furthermore, let $\Phi_{S\rightarrow S}$ be a channel admitting $m\ge2$ Kraus operators
$K_1,\ldots,K_m$ such that $[H_S,K_a]=\omega_aK_a$, for some collection $\{\omega_a \in \mathbb{R}\}_{a=1}^m
$.
Suppose further that the set of operators $\{K_a^\dagger K_b\}_{a,b=1}^m$ is linearly
independent and that $\omega_{a}=0$ for some $a \in [m]$.
Furthermore, let us define
\begin{align}
    Z_\Phi\coloneqq\sum_a e^{\beta\omega_a},\quad 
    \kappa(\Phi)
    \coloneqq
    \min_{\sum_{a,b}|c_{ab}|^2=1}
    \left\|\sum_{a,b}c_{ab}K_a^\dagger K_b\right\|_2
    .
\end{align}
Then for any $0\le \varepsilon < \min \{ \kappa(\Phi)^2/(2dm)^2, 2(1-Z_\Phi^{-1}) \}$
the one-shot work cost $ W^\varepsilon(\Phi)$ of simulating the time-translation covariant channel $\Phi$ under thermal operations is bounded according to
\begin{align}
\beta^{-1} \ln Z_\Phi+\beta^{-1}  \ln\left(1-\frac{2dm}{\kappa(\Phi)}\sqrt\varepsilon
       \right)\le W^\varepsilon(\Phi)
   \le
       \beta^{-1}\ln Z_\Phi+\beta^{-1}\ln(1-\varepsilon/2).
    \label{eq:theorem_bounds_explicit}
\end{align}
In particular,
\begin{align}
  W(\Phi)
    =\lim_{\varepsilon\rightarrow 0^+}
        W^\varepsilon(\Phi)
    =\beta^{-1}\ln Z_\Phi.
    \label{eq:theorem_exact_explicit}
\end{align}
\end{lemma}

\begin{proof}[Proof of upper bound]
By assumption, up to relabeling we can assume that for $a = 1$ we have $\omega_{a}=0$. Then we can always construct the $m$-dimensional ancilla $A$ with orthonormal basis $\{|a \rangle_A\}_{a=1}^m$ and Hamiltonian $H_A=-\sum_a\omega_a\ketbra{a}_A$. Then we can identify:
\begin{align} \label{subeq:propoerties}
   Z_A^\beta \coloneqq \tr (e^{-\beta H_A})
      =\sum_a e^{\beta\omega_a} = Z_\Phi, \qquad 
    \tau_A^\beta
    =Z_\Phi^{-1}\sum_a
e^{\beta\omega_a}\ketbra{a}_A,
    \qquad
    \langle 1|\tau_A^\beta|1\rangle=Z_\Phi^{-1},
\end{align}
where the final equality follows from the assumption that $H_A \ket{1}_A = 0$. Moreover, let us construct the partial isometry $V_{SA} : \H_{SA} \rightarrow \H_{SA}$:
\begin{align}
 V_{SA} \coloneqq \sum_a K_a \otimes \ketbra{a}{1}.
\end{align}
We can readily verify that $V_{SA}^\dagger V_{SA} =\id_S \otimes \ketbra{1}_A $ due to $\sum_a K_a^\dagger K_a = \id$.  Moreover, for all $t \in \mathbb{R}$ we have
\begin{align}
    e^{-i H_{SA}t} V_{SA} e^{iH_{SA}t}=\sum_a e^{-iH_S t}K_a e^{iH_S t} \otimes e^{i \omega_a t}\ketbra{a}{1} = \sum_a e^{-i \omega_a t} K_a \otimes e^{i \omega_a t}\ketbra{a}{1} = V_{SA},
\end{align}
and therefore, differentiating this expression and evaluating it at $t=0$ implies that $[V_{SA},H_{SA}]=0$. By \propref{prop:energy_conserving_unitary_extension}, we can extend $V_{SA}$ to an energy conserving unitary $U_{SA}$ such that 
\begin{align}
U_{SA} \ket{\psi}_S \otimes \ket{1}_A = V_{SA}\ket{\psi}_S \otimes \ket{1}_A,
\end{align}  
for all $\ket{\psi}\in\H_S$. Therefore, the resource state $ \ketbra{1}_A$ on $\H_A$ allows for the exact implementation of $\Phi$ under thermal operations according to:
\begin{align}
    \tr_A
  [U(\rho_S\otimes \ketbra{1}_A)U^\dagger]
    =\tr_A
  [V(\rho_S\otimes \ketbra{1}_A)V^\dagger] =\tr_A
      \left[
      \sum_{a,b}K_a\rho K_b^\dagger
      \otimes\ketbra{a}{b}_A
      \right]=\sum_a K_a\rho K_a^\dagger
      =\Phi(\rho).
\end{align}

To construct constraints on approximate implementations of $\Phi$, let us replace $ \ketbra{1}_A$ with the noisy resource:
\begin{align}
    \eta_u=(1-u) \ketbra{1}_A+u\tau_A^\beta,
    \qquad 0\le u\le1,
\end{align}
and denote the resulting channel by
\begin{align}
    \Psi_u(\rho)
\coloneqq \tr_A[U(\rho\otimes\eta_u)U^\dagger].
\end{align}
Then for any reference system $R$ and density operator $\rho_{RS}$,
unitary invariance of the trace norm, and contractivity of the trace norm under
partial trace imply that
\begin{align}
    \|(\operatorname{id}_R\otimes(\Psi_u-\Phi))
       (\rho_{RS})\|_1
\le\|\rho_{RS}\otimes(\eta_u-\ketbra{1})\|_1 =\|\eta_u-\ketbra{1}\|_1= u\|\tau_A^\beta-\ketbra{1}\|_1.
\end{align}
Maximizing this expression over all reference systems $R$ and all possible states $\rho_{RS}$ therefore gives
\begin{align} \label{subeq:diamond_norm_psi_u}
    \|\Psi_u-\Phi\|_\diamond
    \le u\|\tau_A^\beta-\ketbra{1}\|_1= u\norm{(Z_\Phi^{-1} -1)\ketbra{1} +  Z_\Phi^{-1} \sum_{a \neq 1} e^{\beta \omega_a}\ketbra{a}}_1=2u(1-Z_\Phi^{-1}),
\end{align}
where the first equality uses \eqref{subeq:propoerties}.

It remains to evaluate the work cost of preparing the noisy resource state $\eta_u$ with thermal operations.
Both $\eta_u$ and $\tau_A^\beta$ are diagonal in the
eigenbasis of $H_A$ and their population ratios are given by
\begin{align}
    \frac{\langle a|\eta_u|a\rangle}
         {\langle a|\tau_A^\beta|a\rangle}
    =
    \begin{cases}
        (1-u)Z_\Phi+u, & a=1,\\
        u, & a\ne 1.
    \end{cases}
\end{align}
The first ratio is the largest (due to $Z_\Phi \ge 1$). Hence,
\begin{align}
    W_{\rm form}(\eta_u)=\beta^{-1}D_{\max}(\eta_u\Vert\tau_A^\beta)=\beta^{-1}\ln[(1-u)Z_\Phi+u].
\end{align}

Choose $u =\varepsilon/[2(1-Z_\Phi^{-1})]$. With this choice, our assumption that
$0\le\varepsilon\le2(1-Z_\Phi^{-1})$
ensures that $u\in[0,1]$ and, by \eqref{subeq:diamond_norm_psi_u}, 
$\|\Psi_u-\Phi\|_\diamond\le\varepsilon$. Since $\eta_u$ is a feasible resource enabling the $\varepsilon$-simulation of $\Phi$, we obtain
\begin{align}
    W^\varepsilon(\Phi)
    \le W_{\rm form}(\eta_u)
   =\beta^{-1}\ln[(1-u)Z_\Phi+u] =\beta^{-1}\ln[Z_\Phi(1-\varepsilon/2)],
\end{align}
as claimed.
\end{proof}

\begin{proof}[Proof of lower bound]
We show that every feasible implementation requires the
claimed amount of work. To this end, consider an arbitrary $\varepsilon$-implementation $\Psi$ of $\Phi$:
\begin{align}
    \Psi(\rho)
    =\tr_E
      [U(\rho_S\otimes\sigma_E)U^\dagger],
   \qquad
    \|\Psi-\Phi\|_\diamond&\le\varepsilon,
\end{align}
where $\sigma_E \coloneqq \eta_A \otimes \tau_B^\beta$ is the combined state of  the resource system $A$ with the state of the thermal bath system $B$, $E=AB$, $H_E=H_A+H_B$, and $[U,H_S+H_E]=0$. 

Let $w \coloneqq \beta^{-1}D_{\max}(\eta_A ||\tau_A)$. Then
Lemma~\ref{lem:resource_domination_explicit} gives the following operator inequality
\begin{align}
    \sigma\le t\tau,
    \qquad t=e^{\beta w}.
    \label{eq:proof_domination_explicit}
\end{align}
Our goal is to lower-bound this coefficient $t$.

First, we extract approximate orthogonality relations
from the implementation error.
Linear independence of $\{K_a^\dagger K_b\}_{a,b}$
implies linear independence of $\{K_a\}_a$: if
$\sum_a c_aK_a=0$, multiplication by $K_b^\dagger$
for any fixed $b$ gives
$\sum_a c_aK_b^\dagger K_a=0$, hence every $c_a=0$.
Lemma~\ref{lem:projected_dilation_explicit} therefore
provides operators $B_a$ on $E$ such that
\begin{align}
    V_{SE}=\sum_a K_a\otimes B_a,
    \qquad
    [H_E,B_a]=-\omega_aB_a, \label{subeq:Ba_commutatorss}
\end{align}
and
\begin{align} \label{subeq:Y_bound_eps}
    Y
  \coloneqq
    (\id_S\otimes\sqrt{\sigma})(V^\dagger V-\id_{SE})
    (\id_S\otimes\sqrt{\sigma}),
    \qquad
    \|Y\|_1&\le2d\sqrt{\varepsilon}.
\end{align}
Using $\sum_aK_a^\dagger K_a=\id_S$, we can write
\begin{align}
    Y=\sum_{a,b}K_a^\dagger K_b\otimes D_{ab}, \qquad
    D_{ab}\coloneqq
    \sqrt{\sigma}
    (B_a^\dagger B_b-\delta_{ab}\id_E)
    \sqrt{\sigma}.
\end{align}
By \eqref{subeq:Y_bound_eps}, we know that the  total operator $Y_{SE}$ is small for sufficiently small $\varepsilon$. Now we shall use the linear independence of the system operators $K_a^\dagger K_b$ in conjunction with the findings of Lemma~\ref{lem:coefficient_recovery_explicit}  to show that this implies that each $D_{ab}$ must  also be small for sufficiently small $\varepsilon$.
In particular, Lemma~\ref{lem:coefficient_recovery_explicit} supplies operators $F_{ab}$ on $S$ satisfying 
\begin{align}
   \tr(F_{ab}^\dagger K_c^\dagger K_e ) = \delta_{ac} \delta_{be}, \quad \norm{F_{ab}}_\infty\le \kappa(\Phi)^{-1}.
 \end{align}
Applying this to part of $Y$ yields:
 \begin{align}
   \tr_S [(F_{ab}^\dagger \otimes \id_E) Y] = \sum_{c,e} \tr (F_{ab}^\dagger K_c^\dagger K_e) D_{ce} = \sum_{c,e} \delta_{ac} \delta_{be} D_{ce} = D_{ab}.
 \end{align}
 The same Lemma~\ref{lem:coefficient_recovery_explicit} tells us that 
 \begin{align}
     \norm{ \tr_S [(F_{ab}^\dagger \otimes \id_E) Y]}_1 \le \norm{F_{ab}}_\infty \norm{Y}_1.
 \end{align}

Combining these facts yields
\begin{align}
\norm{ \sqrt{\sigma}
    (B_a^\dagger B_b-\delta_{ab}\id_E)
    \sqrt{\sigma}}_1 =    \|D_{ab}\|_1
    \le\norm{F_{ab}}_\infty \norm{Y}_1
    \le\frac{2d}{\kappa(\Phi)}\sqrt{\varepsilon}.
    \label{eq:proof_Gram_bound_explicit}
\end{align}

We next combine these relations into a single operator
to which Lemma~\ref{lem:thermal_weight_explicit} applies.
Set $z_a\coloneqq e^{\beta\omega_a}$ and let us construct the vector space
\begin{align}
    \mathcal K=\bigoplus_{a=1}^m\mathcal H_E.
\end{align}
Define the linear map $X:\mathcal K\to\mathcal H_E$ by
\begin{align}
    X(\xi_1\oplus\cdots\oplus\xi_m)
    \coloneqq\sum_a\sqrt{z_a}B_a\sqrt{\sigma}\,\xi_a,
\end{align}
and define positive operators on $\mathcal K$ by
\begin{align}
    \Sigma=\bigoplus_a z_a\sigma,
    \qquad
    \Theta=\bigoplus_a z_a\tau.
\end{align}
Since $z_a \ge 0$ for all $a \in [m]$ and $\sigma, \tau$ are valid quantum states, we immediately have $\Sigma, \Theta \ge 0$. Moreover, Eq.~\eqref{eq:proof_domination_explicit} and
$\tr(\sigma)=1$ imply that
\begin{align}
    \Sigma\le t\Theta,
    \qquad
    \tr \Sigma= \sum_a z_a = Z_\Phi.
\end{align}

The energy-commutator relation for $B_a$ in \eqref{subeq:Ba_commutatorss} implies
\begin{align}
    e^{-\beta H_E}B_a e^{\beta H_E}
    =e^{\beta\omega_a}B_a,
\end{align}
and therefore $\tau B_a=z_aB_a\tau$.
Since $\tau$ commutes with $\sqrt{\sigma}$,
each block of $X$ therefore satisfies
\begin{align}
    \tau(\sqrt{z_a}B_a\sqrt{\sigma})
    =(\sqrt{z_a}B_a\sqrt{\sigma})(z_a\tau),
\end{align}
and hence $ \tau X=X\Theta$. We have confirmed that for the above choice of $\Sigma$, $\Theta$, $t$, $\tau_E$, and $X$, the conditions of Lemma~\ref{lem:thermal_weight_explicit} apply. Applying Lemma~\ref{lem:thermal_weight_explicit} then supplies the desired lower bound on $t$: 
\begin{align} \label{subeq:t_bound1}
  t \ge \tr (\Sigma) - \norm{X^\dagger X - \Sigma}_1 = Z_\Phi- \norm{X^\dagger X - \Sigma}_1.
\end{align}

It remains to bound the second term.
Identifying $\mathcal K$ with
$\mathbb C^m\otimes\mathcal H_E$, the block expansion of $X^\dagger X-\Sigma$ is
\begin{align}
    X^\dagger X-\Sigma
    =\sum_{a,b}|a\rangle\langle b|
      \otimes\sqrt{z_az_b}\,D_{ab}.
\end{align}
Because $\||a\rangle\langle b|\|_1=1$, the triangle
inequality and multiplicativity of the trace norm
under tensor products give
\begin{align}
    \|X^\dagger X-\Sigma\|_1
    \le\sum_{a,b}\sqrt{z_az_b}\,\|D_{ab}\|_1\le\frac{2d}{\kappa(\Phi)}\sqrt{\varepsilon}
       \left(\sum_a\sqrt{z_a}\right)^2\le\frac{2dm}{\kappa(\Phi)}
       Z_\Phi\sqrt{\varepsilon}. \label{subeq:t_bound2}
\end{align}
The second inequality uses
\eqref{eq:proof_Gram_bound_explicit} and the third uses the
Cauchy-Schwarz inequality,
$(\sum_a\sqrt{z_a})^2\le m\sum_a z_a=mZ_\Phi$.
Combining \eqref{subeq:t_bound1} and \eqref{subeq:t_bound2} gives
\begin{align}
    e^{\beta w} =t \ge Z_\Phi
       \left(1-\frac{2dm}{\kappa(\Phi)}
       \sqrt{\varepsilon}\right). \label{subeq:ebetawww}
\end{align}
The assumed restriction
$\varepsilon<\kappa(\Phi)^2/(4d^2m^2)$
ensures that the expression on the RHS of \eqref{subeq:ebetawww} is strictly positive.
Taking logarithms gives
\begin{align}
w \ge  \beta^{-1}\ln Z_\Phi+
      \beta^{-1} \ln\left(1-\frac{2dm}{\kappa(\Phi)}
       \sqrt{\varepsilon}\right).
\end{align}
Since the choice of implementation was arbitrary, this bound holds for every achievable formation cost of every feasible resource. Taking the corresponding infimum therefore proves the lower bound on
$W^\varepsilon(\Phi)$. \end{proof}

\section{Generalized Landau--Streater channels}

\subsection{Some basic properties}

Fix $0<\beta < \infty$, $0\le\Omega < \infty$.
For the convenience of the reader, we shall recall the definition of the qutrit channel which we use to construct our composite Gibbs-preserving covariant map:
\begin{align}\label{eq:Q_appx}
    \mathcal Q_\Omega(\rho)
    =\sum_{s\in\{0,+,-\}}A_s^\Omega\rho A_s^{\Omega\dagger},
\end{align}
with Kraus operators
\begin{align} \label{eq:Kraus_A_i_appendix}
    A_0^\Omega\coloneqq \frac{\ketbra{0}
              -\sqrt{x}\ketbra{2}}{\sqrt{1+x}},
 \qquad 
    A_+^{\Omega}
    \coloneqq\sqrt{\frac{x}{1+x}}
       \bigl(\ketbra{1}{0}+\ketbra{2}{1}\bigr),
  \qquad
    A_-^\Omega \coloneqq \frac{\ketbra{0}{1}+\ketbra{1}{2}}
            {\sqrt{1+x}},
\end{align}
where $x \coloneqq e^{-\beta \Omega} \in(0,1]$.
Let us first verify our claim that this is a Gibbs-preserving covariant channel. 
The products of the form $A_s^{\Omega\dagger}A_s^\Omega$ are
\begin{align} \label{eq_app:A's}
    A_0^{\Omega\dagger} A_0^\Omega
       =\frac{\operatorname{diag}(1,0,x)}{1+x}, \qquad
    A_+^{\Omega\dagger} A_+^\Omega
       =\frac{\operatorname{diag}(x,x,0)}{1+x},\qquad
    A_-^{\Omega\dagger} A_-^\Omega
       =\frac{\operatorname{diag}(0,1,1)}{1+x}.
\end{align}
Their sum is $\id_3$, so $\mathcal Q_\Omega$ is trace preserving.
Fixing the qutrit Hamiltonian  $H_Q^\Omega=\Omega(|1\rangle\langle1|+2|2\rangle\langle2|)$ for any choice of $\Omega \ge 0$, we have
\begin{align}
    [H_Q^\Omega,A_0^\Omega]=0,
    \qquad
    [H_Q^\Omega,A_\pm^\Omega]=\pm\Omega A_\pm^\Omega.
\end{align}
Each Kraus operator therefore has a definite energy shift,
which confirms that $\mathcal Q_\Omega$ is time-translation covariant.
Furthermore, direct substitution gives
\begin{align}
    \mathcal Q_\Omega\bigl(\operatorname{diag}(1,x,x^2)\bigr)
    =\operatorname{diag}(1,x,x^2).
\end{align}
Thus $\mathcal Q_\Omega$ preserves its Gibbs state.
In particular, $\mathcal Q_0$ preserves $\id_3/3$.
Since the global Gibbs state is
\begin{align}
    \tau_S^\beta
    =\frac{\operatorname{diag}(1,x,x^2)}{1+x+x^2}
      \otimes\left(\frac{\id_3}{3}\right)^{\otimes(n-1)},
\end{align}
the product channel $\Gamma^{\Omega}_n$ is also
Gibbs preserving and covariant.

\begin{lemma} \label{lemma:F_Kraus_lambda} Fix $0<\beta < \infty$, $0\le\Omega < \infty$, $x = e^{-\beta \Omega} \in (0,1]$. Moreover, let $n\ge1 $ be an integer and set $d=3^n$. Then the channel $\Gamma^{\Omega}_n =\mathcal Q_\Omega\otimes
     \mathcal Q_0^{\otimes(n-1)}$ (defined through \eqref{eq:Q_appx} and \eqref{eq:Kraus_A_i_appendix}) admits a Kraus decomposition $\{F_a\}_{a=1}^d$, which satisfies
\begin{align}
    \kappa(\Gamma_n^\Omega) \coloneqq  \min_{\sum_{a,b}|c_{ab}|^2=1}
    \left\|\sum_{a,b}c_{ab}F_a^\dagger F_b\right\|_2 \ge \frac{x}{d} >0.
\end{align}
Consequently, the products $\{F_a^\dagger F_b\}_{a,b=1}^d$ are linearly independent.
\end{lemma}
\begin{proof}
First let us consider the single qutrit channel $\mathcal Q_\Omega$ for any choice of $0 \le \Omega < \infty$.
As in the proof of \lemref{lem:coefficient_recovery_explicit}, we shall introduce the linear map
\begin{align}
    \mathcal L_x(M)
    \coloneqq
    \sum_{s,t\in\{0,+,-\}}M_{st}A_s^\dagger A_t,
    \qquad M\in\mathbb M_3(\mathbb{C}),
\end{align}
such that, by definition, we have
\begin{align}
    \kappa(\mathcal Q_\Omega) = \min_{\norm{M}_2=1} \norm{\L_x(M)}_2 .
\end{align}
Our proof will proceed by establishing that for every $M \in M_3(\mathbb{C})$ we have
\begin{align}
    \|\mathcal L_x(M)\|_2
    \ge\frac{x}{3}\|M\|_2,
    \label{eq:local_coefficient_bound}
\end{align}
where $\|\cdot\|_2$ denotes the Hilbert--Schmidt norm.
By definition, this implies
$\kappa(\mathcal Q_\Omega)\ge x/3$ and specifically for the case where $\Omega = 0 $ this gives $\kappa(\mathcal Q_0)\ge 1/3$.

To this end, write $M=M_{\mathrm{diag}}+M_{\mathrm{off}}$ for its
diagonal and off-diagonal parts in the coefficient basis
ordered as $(0,+,-)$. These parts have disjoint support, so $\|M\|_2^2 = \sum_{s,t} \abs{M_{s,t}}^2
    =\|M_{\mathrm{diag}}\|_2^2
     +\|M_{\mathrm{off}}\|_2^2$.
Moreover, direct calculation gives
\begin{align}
    \mathcal L_x(M_{\mathrm{off}})
    &=\frac{1}{1+x}
    \begin{pmatrix}
        0&M_{0-}&\sqrt{x}\,M_{+-}\\
        M_{-0}&0&-xM_{+0}\\
        \sqrt{x}\,M_{-+}&-xM_{0+}&0
    \end{pmatrix}; \notag \\ 
    \mathcal L_x(M_{\mathrm{diag}}) &= \frac{1}{1+x}
    \begin{pmatrix}
        M_{00} + x M_{++}&0&0\\
        0&xM_{++} +M_{--}&0\\
       0&0&xM_{00} + M_{--}
    \end{pmatrix},
\end{align}
and hence $\norm{\L_x(M)}_2^2 = \norm{\L_x(M_{\rm diag})}_2^2 +\norm{\L_x(M_{\rm off})}_2^2 $.
Each coefficient of $M_{\rm off}$ occupies a distinct entry of $\L_x(M)$ scaled by a prefactor which is at least $x/(1+x)$ (since $0<x\le1$). Summing the squared absolute values of the entries therefore yields
\begin{align}
    \|\mathcal L_x(M_{\mathrm{off}})\|_2^2
    \ge\frac{x^2}{(1+x)^2}\|M_{\mathrm{off}}\|_2^2 \ge\frac{x^2}{4}\|M_{\mathrm{off}}\|_2^2.
    \label{eq:local_off_diagonal_bound}
\end{align}

For the diagonal part, let
$c=(M_{00},M_{++},M_{--})^{\mathsf T}$.
The matrix $\L_x(M_{\rm diag})$ is diagonal, with entry vector $y=B_xc$, where
\begin{align}
    B_x\coloneqq \frac{1}{1+x}
    \begin{pmatrix}
        1&x&0\\
        0&x&1\\
        x&0&1
    \end{pmatrix},
    \qquad
    B_x^{-1}=
    \begin{pmatrix}
        1&-1&1\\
        1&x^{-1}&-x^{-1}\\
        -x&x&1
    \end{pmatrix},
\end{align}
and we have $ \|\mathcal L_x(M_{\mathrm{diag}})\|_2
    =\|y\|_{\ell^2}$ whilst $ \|M_{\mathrm{diag}}\|_2
    =\|c\|_{\ell^2}$ where $\|v\|_{\ell^2}$ denotes the Euclidean norm of the vector $v$.
Since $c=B_x^{-1}y$,
\begin{align}
    \|c\|_{\ell^2}
    \le\|B_x^{-1}\|_\infty\|y\|_{\ell^2},
\end{align}
which follows from the definition $\norm{X}_\infty = \max_{\norm{u}_{\ell^2 }\le 1} \norm{X u}_{\ell^2}$ of the operator norm.
Moreover,
\begin{align}
\|B_x^{-1}\|_\infty^2\le\|B_x^{-1}\|_2^2=5+2x^{-2}+2x^2\le9x^{-2}.
\end{align}
Consequently,
\begin{align}
    \|\mathcal L_x(M_{\mathrm{diag}})\|_2
    =\|y\|_{\ell^2}
    \ge\frac{x}{3}\|c\|_{\ell^2}
    =\frac{x}{3}\|M_{\mathrm{diag}}\|_2.
    \label{eq:local_diagonal_bound}
\end{align}

Finally, $\mathcal L_x(M_{\mathrm{diag}})$ is diagonal
and $\mathcal L_x(M_{\mathrm{off}})$ is off-diagonal,
so these outputs are orthogonal in the Hilbert--Schmidt
inner product. Combining
\eqref{eq:local_off_diagonal_bound} and
\eqref{eq:local_diagonal_bound}, we obtain
\begin{align}
    \|\mathcal L_x(M)\|_2^2
    =\|\mathcal L_x(M_{\mathrm{diag}})\|_2^2
      +\|\mathcal L_x(M_{\mathrm{off}})\|_2^2\ge\frac{x^2}{9}\|M_{\mathrm{diag}}\|_2^2
      +\frac{x^2}{4}\|M_{\mathrm{off}}\|_2^2 \ge\frac{x^2}{9}\|M\|_2^2.
\end{align}
Taking square roots proves
\eqref{eq:local_coefficient_bound}. In particular,
\begin{align}
    \kappa(\mathcal Q_\Omega)
    =\min_{\|M\|_2=1}\|\mathcal L_x(M)\|_2
    \ge\frac{x}{3}>0.
\end{align}
Thus $\mathcal L_x$ is injective, and the nine Kraus
products $\{A_s^\dagger A_t\}_{s,t}$ are linearly independent.

Now let us focus our attention on the product channel $\Gamma^{\Omega}_n$, which admits the
$m=3^n=d$ Kraus operators
\begin{align}
    F_a
    =A_{a_1}^\Omega\otimes
      \bigotimes_{j=2}^n A_{a_j}^0,
    \qquad
     a\in\{0,+,-\}^n.
\end{align}
To identify its coefficient map, consider
$\ketbra{a}{b}
=\bigotimes_{j=1}^n|a_j\rangle\langle b_j|$.
By definition,
\begin{align}
    \mathcal L_{\Gamma}
      (\ketbra{a}{b})
    =F_{a}^\dagger F_{b}=\mathcal L_x(|a_1\rangle\langle b_1|)
      \otimes\bigotimes_{j=2}^n
      \mathcal L_1(|a_j\rangle\langle b_j|).
\end{align}
Since the set of matrices $\{\ketbra{ a}{ b} \}_{ a,  b}$ form a basis for $M_{3^n}(\mathbb{C})$, linearity gives
\begin{align}
    \mathcal L_{\Gamma}
    =\mathcal L_x\otimes\mathcal L_1^{\otimes(n-1)}.
\end{align}
This identity holds on arbitrary coefficient matrices,
which need not themselves factor as tensor products.
Singular values of tensor-product maps are products of
the singular values of their factors, as follows by
tensoring their singular-value decompositions.
Consequently,
\begin{align}
    \kappa(\Gamma^{\Omega}_n)
    =\kappa(\mathcal Q_\Omega)
      \kappa(\mathcal Q_0)^{\,n-1}\ge\frac{x}{3}\left(\frac{1}{3}\right)^{n-1}=\frac{x}{3^n}
      =\frac{x}{d}>0.
\end{align}
By definition, the fact that $ \kappa(\Gamma^{\Omega}_n)$ is strictly positive ensures that
the Kraus products
$\{F_{ a}^\dagger F_{ b}\}_{ a, b}$
are linearly independent.
\end{proof}

\subsection{Proof of Theorem~\ref{thm:qutrit_family_bounds}}
\label{appx:qutrit_bounds}

We are now in a position to prove our main result, which follows by applying \lemref{lemma:extreme_cov_bounds} to the channel $\Gamma\coloneqq\Gamma_n^\Omega$.

\workcost*

\begin{proof}
Throughout, let us fix arbitrary $n \ge 1 $ and $\Omega \ge 0$, and let $x\coloneqq e^{-\beta\Omega}\in(0,1]$. We shall begin by verifying the hypotheses of \lemref{lemma:extreme_cov_bounds} for the Kraus representation of $\Gamma = \Gamma_n^\Omega$ given in \lemref{lemma:F_Kraus_lambda}:
\begin{align}
    F_a\coloneqq A_{a_1}^\Omega\otimes\bigotimes_{j=2}^n A_{a_j}^0,
    \qquad a=(a_1,\dots,a_n)\in\{0,+,-\}^n,
\end{align}
with $A_s^\Omega$ defined in \eqref{eq:Kraus_A_i_appendix}. This representation has $m=3^n=d\ge3$ Kraus operators $\{F_a\}_a$ which further satisfy:

\begin{itemize}
    \item \textit{Energy shifts.} Since $H_S=H_Q\otimes\id^{\otimes(n-1)}$ acts non-trivially only on the first qutrit,
\begin{align}
    [H_S,F_a]=[H_Q,A_{a_1}^\Omega]\otimes\bigotimes_{j=2}^nA_{a_j}^0=\omega_{a_1}F_a,
    \qquad
    \omega_0=0,\quad\omega_\pm=\pm\Omega .
\end{align}
In particular, $\omega_a=0$ for every label with $a_1=0$.
\item \textit{Linear independence.} By \lemref{lemma:F_Kraus_lambda}, $\kappa(\Gamma)\ge x/d>0$, so the products $\{F_a^\dagger F_b\}_{a,b=1}^d$ are linearly independent.
\end{itemize}

Therefore, all hypotheses of \lemref{lemma:extreme_cov_bounds} hold.

Before applying it, let us compute an expression for $ Z_\Gamma$. Each value of $a_1\in\{0,+,-\}$ is shared by $3^{n-1}$ labels, so we have
\begin{align}
    Z_\Gamma\coloneqq\sum_a e^{\beta\omega_{a_1}}
    =3^{n-1}\bigl(1+e^{\beta\Omega}+e^{-\beta\Omega}\bigr)
    =e^{\beta\Omega}\,3^{n-1}\bigl(1+x+x^2\bigr)
    =e^{\beta\Omega}Z_S^\beta,
    \label{eq:family_parameters}
\end{align}
where we used $Z_S^\beta=3^{n-1}(1+x+x^2)$. Consequently,  \eqref{eq:theorem_exact_explicit}  of \lemref{lemma:extreme_cov_bounds} immediately provides the exact work cost:
\begin{align}
    W(\Gamma)=\beta^{-1}\ln Z_\Gamma=\Omega+\beta^{-1}\ln Z_S^\beta,
\end{align}
which is \eqref{eq:exact_work_qutrits}.

For the robust statement, first notice that \lemref{lemma:extreme_cov_bounds} applies whenever $0\le\varepsilon<\min\{\kappa(\Gamma)^2/(2dm)^2,\,2(1-Z_\Gamma^{-1})\}$. Using $m=d$ and $\kappa(\Gamma)\ge x/d$,
\begin{align}
    \frac{2dm}{\kappa(\Gamma)}\le\frac{2d^3}{x}=2d^3e^{\beta\Omega},
    \qquad\implies \qquad
    \frac{\kappa(\Gamma)^2}{(2dm)^2}\ge\frac{e^{-2\beta\Omega}}{4d^6},
\end{align}
while $Z_\Gamma\ge3$ gives $2(1-Z_\Gamma^{-1})\ge4/3>e^{-2\beta\Omega}/(4d^6)$. Hence every $\varepsilon\in[0,e^{-2\beta\Omega}/(4d^6))$ is admissible. For any such admissible $\varepsilon$, \eqref{eq:theorem_bounds_explicit} of \lemref{lemma:extreme_cov_bounds} gives
\begin{align}
    W(\Gamma)+\beta^{-1}\ln\Bigl(1-\frac{2dm}{\kappa(\Gamma)}\sqrt\varepsilon\Bigr)
    \le W^\varepsilon(\Gamma)
    \le W(\Gamma)+\beta^{-1}\ln(1-\varepsilon/2).
\end{align}
Since $2dm/\kappa(\Gamma)\le2d^3e^{\beta\Omega}$ and $2d^3e^{\beta\Omega}\sqrt\varepsilon<1$ throughout the window, monotonicity of the logarithm allows us to replace the argument of the first logarithm by $1-2d^3e^{\beta\Omega}\sqrt\varepsilon>0$. This yields
\begin{align}
    W(\Gamma)-f(\varepsilon)\le W^\varepsilon(\Gamma)\le W(\Gamma)-g(\varepsilon),
\end{align}
with $f$ and $g$ as defined in the theorem, which is \eqref{eq:corollary_bounds_explicit}. Finally, $f(\varepsilon),g(\varepsilon)\to0$ as $\varepsilon\to0^+$, and so $W^\varepsilon(\Gamma)\to W(\Gamma)$. This concludes the proof. \end{proof}

\section{Robustness to formation error}
\label{apx:formation_robustness}

Here we demonstrate that our bounds are robust to additional small errors in the athermality resource state preparation procedure. Formally, let us recall the definition in \eqref{eq:approx_wof} of the main text, defining the $\delta$-approximate work of formation for quasi-classical states:
\begin{align}
        W_{\rm form}^\delta( \eta) = \beta^{-1 } \inf_{\norm{\tilde{\eta} - \eta}_1 \le \delta } D_{\max} (\tilde{\eta}|| \tau^\beta).
\end{align}

Then for $\varepsilon\ge0$ and $0\le \delta<2$, for a given channel $\Lambda_{S \rightarrow S}$ let us define the following generalized quantity:
\begin{align}
 \widehat   W^{\varepsilon,\delta}(\Lambda)
    \coloneqq
   \inf_{\T \in \mathbb{O}_{\operatorname{TO}}} 
   \left\{ W_{\rm form}^\delta(\eta_A) \, | \, \Lambda(\cdot) \approx_\varepsilon \T(\cdot \otimes \eta_A) \right\},
    \label{eq:simulation_approximate_formation}
\end{align}
where the infimum is performed over all ancillary density matrices $\eta$ on $\H_A$ such that $[\eta_A, H_A]=0$, finite dimensional Hilbert spaces $\H_A$, Hamiltonians $H_A$, and thermal operations $\T_{SA \rightarrow S}$. Now, suppose that $\eta$ and
$\mathcal T$ achieve
$\|\mathcal T(\cdot\otimes\eta)-\Lambda\|_\diamond\le\varepsilon$, and let
$\tilde\eta$ be any state with $\|\tilde\eta-\eta\|_1\le\delta$. Contractivity of
the trace norm under $\mathcal T$, together with the triangle inequality, gives
\begin{align}
  \norm{ \mathcal T(\,\cdot\,\otimes\widetilde\eta_A)  -\Lambda  }_\diamond
    &\le \norm{\T(\,\cdot\,\otimes\widetilde\eta_A) - \T(\,\cdot\,\otimes \eta_A)}_\diamond +\norm{
        \mathcal T(\,\cdot\,\otimes\eta_A)-\Lambda
   }_\diamond \notag \\
    &\le
    \|\widetilde\eta_A-\eta_A\|_1
    +
   \norm{
        \mathcal T(\,\cdot\,\otimes\eta_A)-\Lambda
   }_\diamond
    \notag\\
    &\le\delta+\varepsilon. \label{subeq:mini_calc}
\end{align}
Dephasing $\tilde\eta$ in the energy eigenbasis increases neither its distance from $\eta$ nor its formation cost, so $\tilde\eta$ may be taken quasi-classical. Hence the smoothed resource is itself an
$(\varepsilon+\delta)$-simulation resource, and since
$W^\delta_{\rm form}\le W_{\rm form}$, we arrive at
\begin{align}
    W^{\varepsilon+\delta}(\Lambda)
    \le\widehat W^{\varepsilon,\delta}(\Lambda)
    \le W^\varepsilon(\Lambda).
\end{align}
Consequently, our lower bounds continue to hold with $\varepsilon$ replaced by
$\varepsilon+\delta$, provided $\varepsilon+\delta$ remains in the regime of validity, while the upper bounds hold unchanged. In particular, the large work
requirement is not an artifact of demanding perfect resource preparation.

\end{document}